\documentclass[journal=apchd5,manuscript=article]{achemso}
\setkeys{acs}{articletitle=true,email=false,maxauthors=10,etalmode=truncate}
\usepackage[T1]{fontenc}
\usepackage{amsmath,amssymb}
\usepackage{graphicx}
\usepackage{booktabs}
\usepackage{xcolor}
\newcommand{\Pe}{\mathrm{Pe}}

\SectionNumbersOff
\renewcommand*{\tocentryname}{For Table of Contents Only}
\renewcommand{\authorsize}{\large\setstretch{1.15}}
\renewcommand{\titlefont}{\raggedright\bfseries\sffamily}
\renewcommand{\authorfont}{\raggedright\normalfont}

\makeatletter
\let\acs@address@list\@empty
\let\acs@author@affil\@empty
\let\acs@author@affil@also\@empty
\let\acs@author@affil@alt\@empty
\renewcommand*{\acs@author@star@aux}{*}
\makeatother

\newcommand{\XiamenOptics}{School of Opto-electronic and Communication Engineering, Xiamen University of Technology, Xiamen, Fujian 361005, China}
\newcommand{\RmitEngineering}{Department of Electrical and Electronic Engineering, School of Engineering, RMIT University, Melbourne, VIC 3001, Australia}
\newcommand{\AdelaideLight}{Centre of Light for Life, School of Biological Sciences, University of Adelaide, Adelaide, SA 5005, Australia}
\newcommand{\StAndrewsPhysics}{SUPA, School of Physics and Astronomy, University of St. Andrews, St. Andrews, KY16 9SS, UK}
\newcommand{\RmitScience}{Department of Physics, School of Science, RMIT University, Melbourne, VIC 3001, Australia}
\newcommand{\authorentry}[2]{%
  \par{\raggedright\hangindent=1em\hangafter=1\noindent\textbf{#1}\enspace\textendash\enspace#2\par}}

\title{Low-Heating Optical Nanorotation through Internal Eccentricity}
\author{Jia~Chen}
\author{Xinchen~Li}
\author{Wansheng~Lin}
\author{Jiyan~Zhang}
\affiliation{\XiamenOptics}
\author{Jiao~Lin}
\affiliation{\RmitEngineering}
\author{Kishan~Dholakia}
\affiliation{\AdelaideLight}
\alsoaffiliation{\StAndrewsPhysics}
\author{Andrew~D.~Greentree}
\author{Qiang~Sun}
\email{qiang.sun@rmit.edu.au}
\affiliation{\RmitScience}

\begin{document}

\begin{abstract}
\setstretch{1.15}
A nanosphere rotating in optical tweezers can probe nanoscale viscosity and torque through its known drag. When absorption supplies the torque, the rotor heats the surrounding water and lowers the viscosity it is meant to measure. Coupled electromagnetic, thermal, and Brownian-dynamics calculations show that scattering from an eccentric core-shell sphere can drive coherent precession in a single-beam optical trap even when the particle absorbs no light. In a 1064-nm trap at 200~mW, a 200-nm-diameter silicon-shell rotor with a displaced silica core precesses at 137~Hz with a phase-coherence P\'eclet number of 2.6. The particle-induced surface temperature rise is only 2.4~K, about one-eleventh of the 26~K required by a same-size ideal absorber in pure axial rotation at matched coherence. For a rotor with a lossless silicon carbide shell, we use a diameter of 180~nm to maintain axial confinement at 532~nm. At 20~mW it reaches 400~Hz and a P\'eclet number of 9.1, with zero particle-induced heating. The displaced core modulates the polarization of light scattered from the trapping beam while the outer surface remains uniform. The simulated signal resolves the direction of rotation in 1.9~ms for the silicon carbide rotor, within one precession period. The scattering torque increases toward the shell magnetic-dipole resonance, and radiation pressure and optical loss set the design window. This work provides a basis for low-heating measurements of local viscosity and torque with submicrometer spheres.
\end{abstract}

\section{Introduction}

Optical tweezers trap and move small particles with the linear momentum of light.\cite{Ashkin1986,Volpe2023} Light also carries angular momentum, and a single tightly focused, circularly polarized beam can both trap and rotate a particle.\cite{Friese1998,Toftul2026} Rotating trapped particles can serve as viscometers and microrheometers,\cite{Bishop2004,Parkin2007} as torque wrenches for single DNA molecules,\cite{LaPorta2004,Deufel2007} and as model systems for driven Brownian motion.\cite{Pesce2009} Recent work has measured the shear viscosity inside a living cell,\cite{Watson2022} obtained the viscosity of a liquid from less than 50~ms of data in the ballistic regime of rotation,\cite{Watson2025} and measured the torque during DNA supercoiling.\cite{Gao2021} \v{S}\'{i}pov\'{a}-Jungov\'{a} et~al.\ reviewed light-driven inorganic motors at the nanoscale.\cite{SipovaJungova2020}

A rotor about 200~nm in diameter could bring viscosity measurements closer to the length scales of cytoplasmic crowding, polymer meshes, and near-wall flows. The light that drives such a probe should add little heat to the fluid, because heating modifies the local viscosity and alters the fluctuations that the probe reads. Such a probe needs to stay trapped in three dimensions, rotate coherently against rotational diffusion, and give a detectable signal. A sphere is a suitable shape for the probe, since its hydrodynamic drag is isotropic and analytically known. An optically isotropic sphere, however, gains spin torque in a circularly polarized plane wave only through absorption,\cite{Marston1984} so the light that turns it also heats the fluid. An ideal 200-nm-diameter absorber in water at 1064~nm needs a surface temperature rise of about 26~K to match the phase coherence of the silicon-shell rotor studied here.

Absorption therefore links the torque and the heating of an optically isotropic sphere. Indeed, the restriction that a lossless, optically isotropic sphere experiences zero optical torque has recently been extended beyond circularly polarized plane waves to arbitrary illumination and photonic environments whenever a lossless, homogeneous, and isotropic host immediately surrounds the sphere.\cite{NoGo2026} Gold spheres about 400~nm in diameter spin at a few kilohertz through absorption,\cite{Lehmuskero2013} and gold nanorods reach tens of kilohertz with a torque dominated by resonant scattering.\cite{Shao2015} Both can undergo substantial absorption-induced heating.\cite{Seol2006,Andren2017} The heated water can itself accelerate the rotation,\cite{Lehmuskero2013} and hot Brownian motion shifts the effective temperatures and viscosities that govern the fluctuations.\cite{Rings2010,Rings2012}

Scattering-driven rotation is established for particles whose anisotropy lies in the material or in the outer shape. Birefringent particles such as nearly spherical vaterite, as well as elongated nanostructures, transfer angular momentum through anisotropic scattering, and residual absorption sets their heating.\cite{Arita2016,Ha2019,SiNanorod2020} For a weakly birefringent sphere much smaller than the wavelength, the spin torque falls steeply with decreasing radius at fixed intensity, making coherent rotation harder to sustain.\cite{Ji2005} High-index Mie resonances can enhance the scattering torque.\cite{Supertorque2025} Janus particles, whose two sides differ in composition, offer another route to the optical rotation of a sphere. Metal-capped Janus particles rotate or orbit in optical traps,\cite{Merkt2006,Zong2015,BronteCiriza2023} polymer Janus spheres can be angularly trapped and oriented by linear polarization,\cite{Gao2020Janus} and Janus nanoparticles are predicted to become stable rotary motors even in light with zero angular momentum.\cite{Ilic2017} The asymmetry of these particles reaches their outer surface, and metal caps absorb light and add thermal forces.

\begin{figure}[!tp]
\centering
\includegraphics[width=\textwidth]{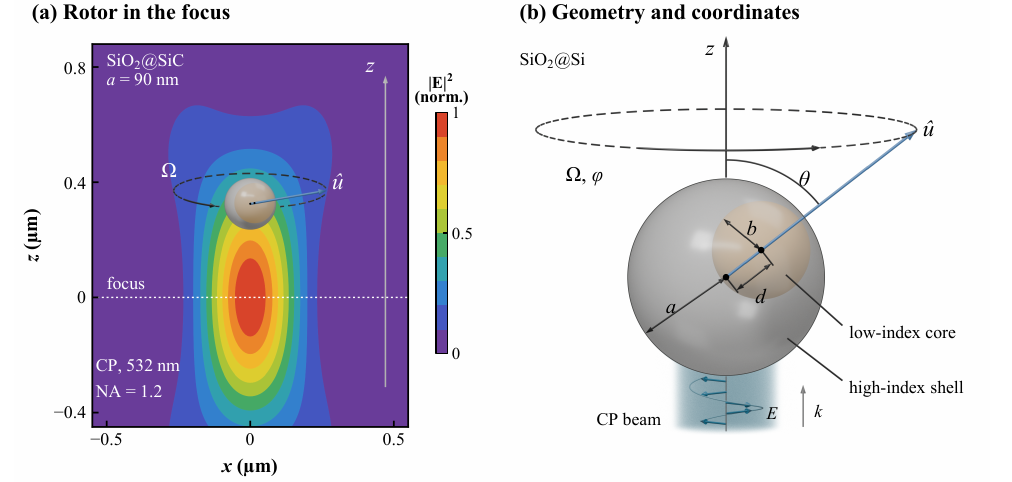}
\caption{An internally eccentric core-shell rotor in a single circularly polarized (CP) beam. (a) SiO$_2$@SiC ($a/b/d=90/70/15$~nm), drawn to scale in the 532-nm, NA~1.2 focus at the orientation-averaged axial-force zero $z^*=0.325$~\textmu m. The color map shows the normalized Richards--Wolf intensity $|\mathbf E|^2$ in the $x$--$z$ plane. The dotted line marks the focal plane. (b) Geometry of SiO$_2$@Si ($a/b/d=100/50/45$~nm), shown schematically at a generic tilt $\theta$. The core of radius $b$ is displaced by $d$ along $\hat u$ inside the shell of radius $a$. The eccentric axis $\hat u$ tilts by $\theta$ from the propagation direction $+z$ and precesses in azimuth $\varphi$ at mean angular frequency $\Omega$.}
\label{fig:concept}
\end{figure}

Internal eccentricity offers an alternative way to break optical symmetry while preserving a uniform spherical outer boundary. A particle whose spherical core is displaced from its center, as illustrated in Fig.~\ref{fig:concept}, presents the optical response of an anisotropic body even when each constituent material is isotropic. In contrast to a Janus particle, its outer surface consists of a single material, so the surface properties and hydrodynamic drag remain uniform over the whole sphere. Earlier theoretical studies examined this geometry under idealized illumination: our previous work compared the two arrangements of core and shell materials by estimating instantaneous rotation rates from torques at prescribed orientations with the shell center pinned at the focus of a weakly focused beam,\cite{Sun2021} and eccentric silicon-core/silica-shell particles have been predicted to be propelled and rotated by two counterpropagating circularly polarized plane waves near Mie resonances.\cite{AbrahamEkeroth2025}

Here, we show through coupled electromagnetic, thermal, and Brownian-dynamics calculations that eccentric core-shell spheres with a transparent high-index shell remain stably trapped in a single circularly polarized beam while their eccentric axes precess coherently with low heating. We consider a displaced low-index core inside a high-index shell so that scattering near the shell magnetic-dipole Mie resonance supplies the torque, while a finite equilibrium tilt of the eccentric axis maintains phase coherence against rotational diffusion and radiation pressure and optical loss define the design window. At matched phase coherence, a 200-nm-diameter SiO$_2$@Si rotor at 1064~nm precesses with about one-eleventh of the particle-induced heating of a same-size ideal absorber; in the lossless 180-nm SiO$_2$@SiC design at 532~nm, scattering drives coherent precession without generating heat in the particle. The displaced core also imprints the direction of rotation on the polarization of light scattered from the trapping beam. These results offer a route to nanoscale viscosity and torque sensing with a sphere whose outer surface consists of a single material and whose rotation is driven and read out by a simple trapping beam.

\section{Results and Discussion}

\subsection{Rotor Design and Figures of Merit}

We consider a sphere of radius $a$ in unbounded water that contains a spherical core of radius $b$, displaced by $d$ along the body axis $\hat u$, as illustrated in Fig.~\ref{fig:concept}b. The axis has tilt $\theta$ from the beam direction $+z$ and azimuth $\varphi$ about it. Materials are written in core@shell notation and geometries as $a/b/d$ in nanometers. Absorbing references have a silica shell around a lossy TiO$_{2-x}$ or Au core and are evaluated at 1064~nm. Scattering designs have a transparent high-index shell, Si at 1064~nm or SiC at 532~nm, around a low-index core with the refractive index of silica, of water (written $n_w$@Si or $n_w$@SiC) or of air. The $n_w$ and air cores stand for generic low-index fillings, and the two designs analyzed in detail have solid silica cores. Seven material combinations and 58 geometries are screened in Section~S5 of the Supporting Information. The particle is held at a bath temperature of $T_0=298.15$~K (25~\textdegree C) in a circularly polarized (CP) Gaussian beam of positive helicity (CP$+$), angular frequency $\omega$, and power $P$ of 5-500~mW at the focal plane, focused to a numerical aperture (NA) of 1.2 with filling factor 1 unless stated otherwise.

The quality of a nanorotor is set by the balance between its driven rotation and its thermal fluctuations. We characterize it with two dimensionless P\'eclet numbers,
\begin{equation}
\Pe_0(P)=\frac{\tau_z(P)}{k_BT_0},\qquad
\Pe_\varphi=\frac{\langle\dot\varphi\rangle}{D_\varphi}.
\label{eq:Pe}
\end{equation}
Here $\tau_z$ is the axial optical torque about the shell center, $k_B$ is the Boltzmann constant, $\langle\dot\varphi\rangle$ is the mean precession rate and $D_\varphi$ is the diffusion coefficient of the azimuth. The static number $\Pe_0$ is used for screening. At a fixed position and orientation, the torque is linear in $P$, so that $\Pe_0(P)=(P/20~\mathrm{mW})\,\Pe_{0,20}$ with $\Pe_{0,20}\equiv\Pe_0(20~\mathrm{mW})$, uniformly averaged over orientations unless stated otherwise. The phase coherence $\Pe_\varphi$ is obtained from Brownian trajectories. It is not linear in $P$, because alignment and heating change with power, and it is quoted together with its power. The scatter of the accumulated phase over one mean period is $1/\sqrt{\pi\Pe_\varphi}$ turns, and we use $\Pe_\varphi=2$, a scatter of 0.40 turns, as a benchmark for drift-dominated rotation. We also report the normalized rate $\Pe_\mathrm{rate}=\langle\dot\varphi\rangle/D_r$, which uses the rotational diffusion coefficient $D_r=k_BT_r/\gamma_r$ with the hot-Brownian temperature $T_r$ and drag coefficient $\gamma_r$ defined in the Methods.

\subsection{Thermal Load of Absorption-Driven Spin}

For a 200-nm-diameter ideal absorber at 1064~nm, reaching $\Pe_\mathrm{abs}\simeq2.6$ by absorption-driven spin requires a particle-induced surface temperature rise (surface rise for short) of about 26~K, independent of the absorbing material, the numerical aperture and the filling factor. The reason is that one absorbed power $P_\mathrm{abs}$ supplies both the drive and the heat. A CP beam with zero orbital angular momentum in its pupil carries axial angular momentum $\sigma\hbar$ per photon, with helicity $\sigma=\pm1$, and tight focusing conserves this total. For an on-axis, rotationally isotropic absorber, the torque is
\begin{equation}
\tau_{z,\mathrm{abs}}=\sigma\,P_\mathrm{abs}/\omega,
\label{eq:Tabs}
\end{equation}
as in a CP plane wave.\cite{Marston1984} The same power is conducted into the water of thermal conductivity $\kappa_w$ and gives the mean surface rise $\Delta T_0=P_\mathrm{abs}/(4\pi\kappa_w a)$. Eliminating $P_\mathrm{abs}$ gives the absorption-channel benchmark
\begin{equation}
\Pe_\mathrm{abs}=\frac{4\pi\kappa_w a\,\Delta T_0}{\omega k_BT_r},
\qquad T_r\simeq T_0+\tfrac34\Delta T_0.
\label{eq:bound}
\end{equation}
Viscosity cancels in this ratio, because heating accelerates the drift and the diffusion alike.

\begin{figure}[!tp]
\centering
\includegraphics[width=\textwidth]{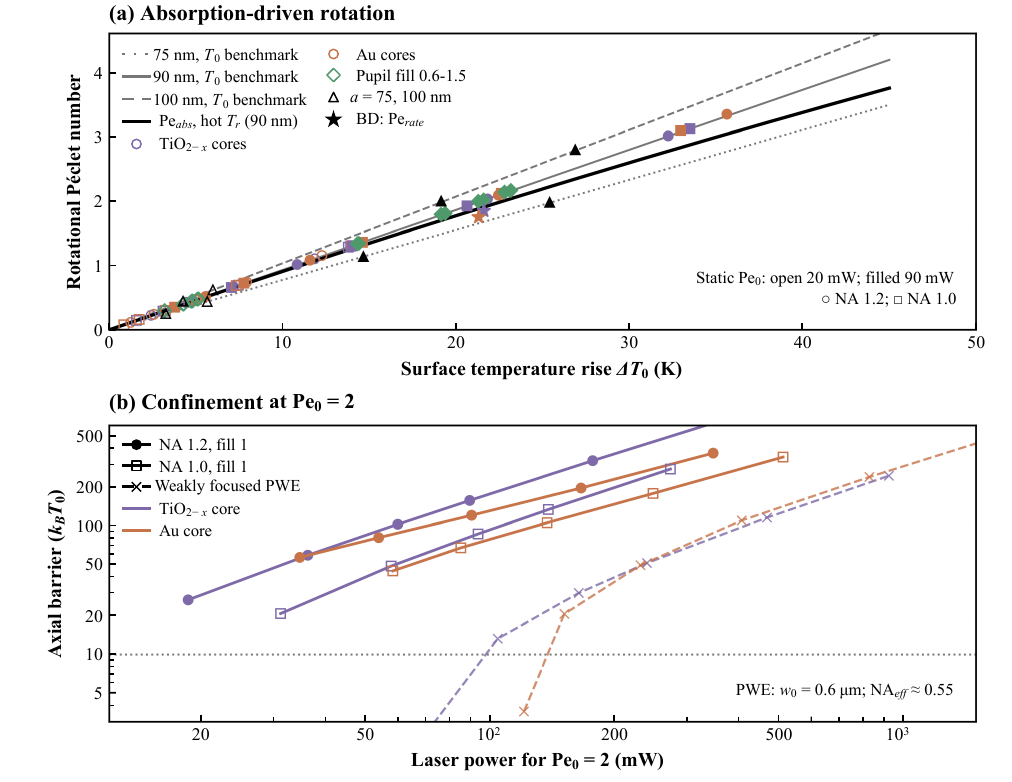}
\caption{Thermal load of absorption-driven spin at 1064~nm. (a) Static $\Pe_0$ versus particle-induced surface rise $\Delta T_0$ for TiO$_{2-x}$ (purple) and Au cores (orange) at NA~1.2 (circles) and 1.0 (squares), at 20~mW (open) and 90~mW (filled). Green diamonds vary the pupil fill and black triangles the radius ($a=75$, 100~nm). Gray curves give Eq.~\eqref{eq:bound} at $T_r=T_0$ for $a=75$ (dotted), 90 (solid) and 100~nm (dashed). The black curve uses the hot-Brownian $T_r$ at $a=90$~nm. Stars give $\Pe_{\mathrm{rate}}$ from Brownian dynamics. (b) Orientation-averaged axial barrier at the power required for $\Pe_0=2$. Filled circles denote NA~1.2, open squares NA~1.0, and crosses the weakly focused plane-wave-expansion beam ($w_0=0.6$~\textmu m, NA$_\mathrm{eff}\approx0.55$). From left to right at NA~1.2, the imaginary part of the core permittivity is $\varepsilon''=0.10$, 0.05, 0.03, 0.02 and 0.01 for TiO$_{2-x}$ cores, and the core radius is $b=40$, 35, 30, 25 and 20~nm for Au cores. The dotted line marks 10\,$k_BT$.}
\label{fig:bound}
\end{figure}

Fig.~\ref{fig:bound}a compares the benchmark with the absorbing designs at their simulated radii. The P\'eclet number per kelvin scales as $a\lambda$ with vacuum wavelength $\lambda$, so smaller particles and shorter wavelengths need more heating. Ten eccentric designs with lossy TiO$_{2-x}$ or Au cores test the relation. Their total torque differs from $P_\mathrm{abs}/\omega$ by only 0.1-1.1\%, and they collapse onto Eq.~\eqref{eq:bound} across numerical apertures and filling factors. At powers sufficient for $\Pe_0=2$, their axial barriers exceed 20\,$k_BT$ in the NA~1.0 and 1.2 foci, as shown in Fig.~\ref{fig:bound}b and listed in Table~S2. The screened designs thus retain axial confinement at powers for which heating is already substantial. Reducing it calls for a torque of scattering origin.

\subsection{Scattering Torque from a Resonant High-Index Shell}

\begin{figure}[!tp]
\centering
\includegraphics[width=\textwidth]{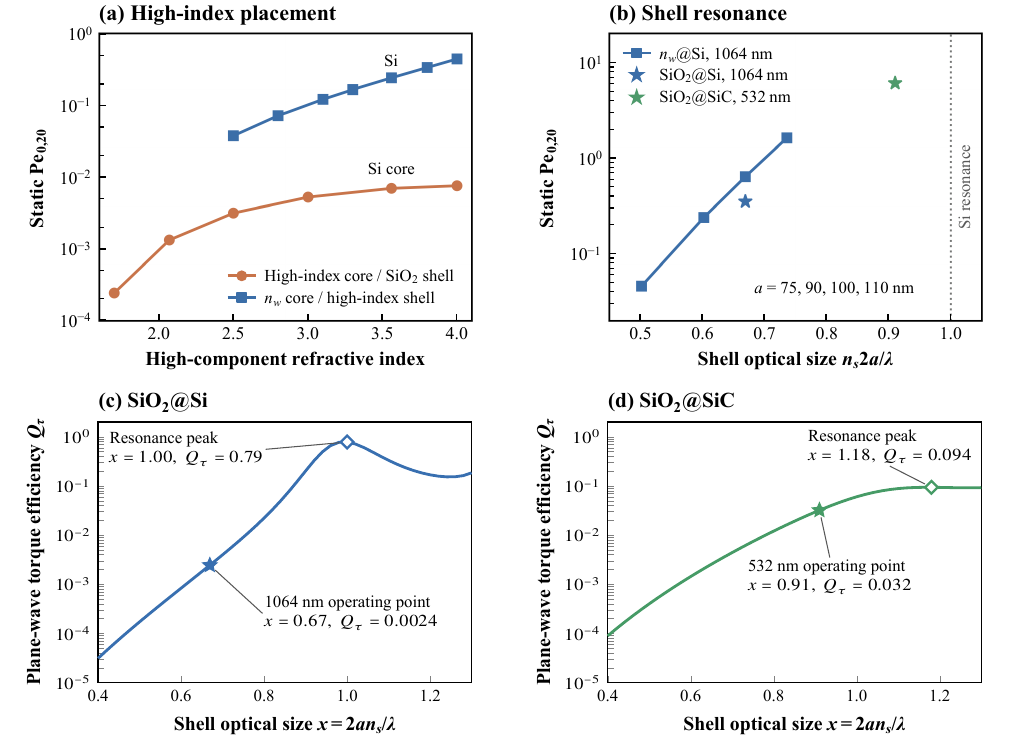}
\caption{Effect of high-index placement and shell resonance on torque. (a) Orientation-averaged $\Pe_{0,20}$ for high-index cores in silica (orange circles) and $n_w$ cores in high-index shells (blue squares), with $a/b/d=90/60/25$~nm at 1064~nm. (b) $\Pe_{0,20}$ versus shell optical size $x=2an_s/\lambda$ ($n_s$ is the real shell index). Blue squares show size-scaled $n_w$@Si at 1064~nm ($a=75$, 90, 100 and 110~nm). Stars mark SiO$_2$@Si at 1064~nm (blue) and SiO$_2$@SiC at 532~nm (green). The dotted line marks the Si resonance. (c, d) Torque efficiency $Q_\tau=\tau_z\omega/(I\pi a^2)$ for the two silica-core designs in a CP plane wave of intensity $I$, with fixed lossless indices and $\hat u\perp z$. The operating points (stars) and peaks (open diamonds) lie at $x=0.67$ and 1.00 for Si, and 0.91 and 1.18 for SiC. Both peaks coincide with magnetic-dipole scattering maxima within the scan resolution (Fig.~S1).}
\label{fig:placement}
\end{figure}

The high-index material is most effective in the outer shell. Displacing the core reduces the spherical symmetry of the particle to axial symmetry about $\hat u$, and the torque arises from the angular momentum carried away by the scattered light. An eccentric Si core inside a silica shell gives only $\Pe_{0,20}=0.007$. Placing Si in the shell of an $n_w$@Si particle with the same outer radius and core geometry raises this value 34-fold to 0.24, as shown in Fig.~\ref{fig:placement}a. A higher shell index and, as shown in Fig.~\ref{fig:placement}b, a larger optical size strengthen the response further.

The contrast comes from a resonance of the high-index shell. High-index dielectric spheres support a magnetic-dipole Mie resonance.\cite{Evlyukhin2012,Kuznetsov2012,Kuznetsov2016} In a CP plane wave, the torque efficiency peaks with the magnetic-dipole scattering for each silica-core design (Fig.~\ref{fig:placement}c,d and Fig.~S1). With shell optical size $x=2a n_s/\lambda$, where $n_s$ is the real shell index, the Si design operates on the long-wavelength side of its resonance at $x=0.67$, where the torque efficiency is about 1/320 of its peak value at $x=1.00$. The SiC design operates at $x=0.91$, where the torque efficiency is about one-third of its peak value at $x=1.18$. The electric- and magnetic-dipole channels supply the dominant positive torque, and a substantial quadrupole contribution opposes it. The displaced core thus perturbs the resonant response of the shell and redistributes axial angular momentum in the scattered light, a mechanism that operates even in a lossless shell.

Two designs with solid silica cores, listed in Table~\ref{tab:designs}, carry the detailed analysis. SiO$_2$@Si at 1064~nm is the main test case. For $a/b/d=100/50/45$~nm, the adopted shell index $3.56+10^{-4}i$ gives a surface rise of 0.24~K at 20~mW and an orientation-averaged torque per kelvin 14 times the absorption-channel value, and absorption contributes only about 5\% of the axial torque for $\hat u\perp z$. SiO$_2$@SiC at 532~nm represents the lossless limit. Its $90/70/15$~nm geometry lies closer to resonance and produces about 18 times the axial torque of the Si design at transverse orientation. Its shell also scatters 18\% of the beam, so we use the smaller radius to maintain axial confinement against radiation pressure (Fig.~\ref{fig:tolerance}a).

\begin{table}[!tp]
\caption{Scattering designs used to test low-heating rotation and the absorbing reference used for comparison. Static quantities are evaluated at 20~mW in the NA~1.2 focus. The axial barrier is calculated from the orientation-averaged axial force.}
\label{tab:designs}
\centering
\small
\begin{tabular}{@{}lccc@{}}
\toprule
 & SiO$_2$@Si & SiO$_2$@SiC & Au@SiO$_2$ (ref.) \\
\midrule
wavelength (nm) & 1064 & 532 & 1064 \\
$a$ / $b$ / $d$ (nm) & 100 / 50 / 45 & 90 / 70 / 15 & 90 / 30 / 55 \\
shell index & $3.56+10^{-4}i$ & 2.69 (lossless) & 1.45 \\
$z^*$ (\textmu m) & 0.601 & 0.325 & 0.121 \\
axial barrier ($k_BT$) & 46 & 37 & 27 \\
$\Pe_{0,20}$, orientation average & 0.35 & 6.0 & 0.44 \\
surface rise $\Delta T_0$ (K) & 0.24 & 0 & 4.7 \\
equilibrium tilt $\theta^*$ & 125\textdegree & 80\textdegree & broad distribution \\
\bottomrule
\end{tabular}

\smallskip
\parbox{0.9\textwidth}{\footnotesize $z^*$ denotes the static orientation-averaged axial-force zero used for screening. The Au reference has a shallow tilt potential of only 0.5\,$k_BT$. All nominal designs have a minimum wall thickness of 5~nm. The sensitivity to residual SiC absorption is reported in Fig.~\ref{fig:tolerance}c, and the crystal-axis dynamics in Fig.~\ref{fig:tolerance}d.}
\end{table}

\subsection{Phase Coherence from a Finite Equilibrium Tilt}

Torque alone does not make a coherent rotor. The asymmetry that produces the spin torque also generates an aligning torque, which draws the eccentric axis toward a preferred tilt and confines the precession to a cone. On this cone the azimuth advances at
\begin{equation}
\dot{\varphi} = \Omega_z - \Omega_\rho\cot\theta,
\label{eq:precession}
\end{equation}
where $\Omega_z=\tau_z/\gamma_r$, $\Omega_\rho=\tau_\rho/\gamma_r$, and $\tau_\rho$ is the torque component along the projection of $\hat u$ onto the transverse plane. The second term arises from the nonconservative transverse torque of the CP focus and adds to the spin contribution for the silica-core designs. The Brownian rates agree with Eq.~\eqref{eq:precession} to within 1-2\%. For viscometry, both $\Omega_z$ and $\Omega_\rho$ scale inversely with the fluid viscosity $\eta$, so relative viscosity changes follow directly from the precession rate $\langle\dot\varphi\rangle \propto 1/\eta$ once calibrated, whereas direct angular-momentum-flux torque measurements capture only $\tau_z$ and best approximate the full drive when $\theta$ lies near 90\textdegree\ as in SiO$_2$@SiC. At fixed tilt the azimuth diffuses with $D_r/\sin^2\theta$, and tilt fluctuations increase this diffusion. A cone that closes around the beam axis can therefore combine a fast mean rate with an incoherent phase.

\begin{figure}[!tp]
\centering
\includegraphics[width=\textwidth]{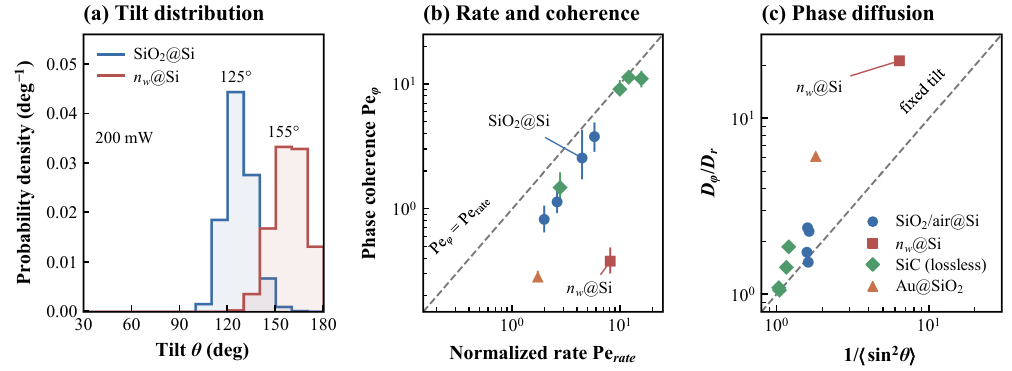}
\caption{Effect of equilibrium tilt on phase coherence. (a) At 200~mW the tilt distributions peak at 125\textdegree\ for SiO$_2$@Si (blue, $a/b/d=100/50/45$~nm) and 155\textdegree\ for $n_w$@Si (red, $a/b=100/67$~nm, 5-nm minimum wall). (b) Phase coherence $\Pe_\varphi$ versus normalized rate $\Pe_\mathrm{rate}=\langle\dot\varphi\rangle/D_r$ for the designs and powers in Table~S5 (16-32 Brownian trajectories per condition, 95\% bootstrap intervals). The dashed line marks equality. (c) Phase diffusion $D_\varphi/D_r$ versus $1/\langle\sin^2\theta\rangle$ with the fixed-tilt prediction (dashed). In (b, c), blue circles denote SiO$_2$@Si and air@Si, the red square $n_w$@Si, green diamonds lossless SiC shells, and the orange triangle Au@SiO$_2$.}
\label{fig:tilt}
\end{figure}

An $n_w$@Si particle with $a/b=100/67$~nm illustrates this failure mode, as shown in Fig.~\ref{fig:tilt}. At 200~mW, its axis settles near $\theta=155$\textdegree, close to the beam axis, and it precesses at 249~Hz, almost twice as fast as SiO$_2$@Si at the same power. Its normalized rate reaches 8.1, yet its phase coherence is only $\Pe_\varphi=0.38$, and 14\% of its mean periods show net backward rotation. Its phase diffusion is 21 times $D_r$, compared with the geometric reference $1/\langle\sin^2\theta\rangle=6.4$, an excess consistent with strong azimuthal fluctuations near the beam axis. By contrast, SiO$_2$@Si settles at 125\textdegree, keeps $D_\varphi$ within a factor of 1.7 of $D_r$ and reaches $\Pe_\varphi=2.6$ at a lower rate. A finite equilibrium tilt, 125\textdegree\ for SiO$_2$@Si and 80-85\textdegree\ for SiO$_2$@SiC, keeps the cone open as power increases.

\subsection{Coherent Precession with an Order of Magnitude Less Heating}

\begin{figure}[!tp]
\centering
\includegraphics[width=\textwidth]{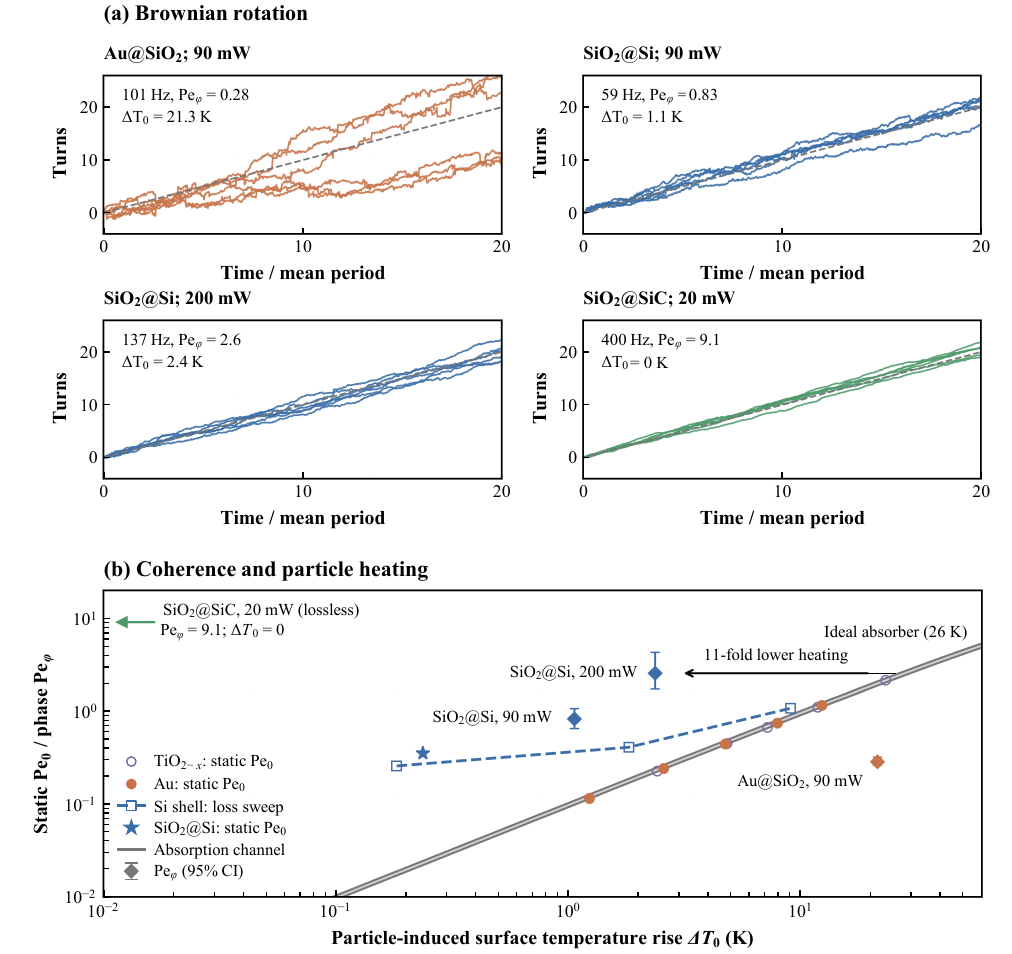}
\caption{Coherent precession and particle heating. (a) Six Brownian trajectories per condition show turns versus time in mean periods (dashed, uniform rotation). Au and Si use 1064~nm, SiC 532~nm. (b) Static $\Pe_0$ (20~mW) and dynamical $\Pe_\varphi$ (diamonds, 95\% intervals) versus particle-induced surface rise. Squares span shell extinction coefficients $k=10^{-4}$ to $5\times10^{-3}$ for $n_w$@Si ($a=90$~nm). The gray band gives Eq.~\eqref{eq:bound} for $a=90$-100~nm at 1064~nm. At matched coherence ($\Pe_\varphi\simeq2.6$), 200-nm-diameter SiO$_2$@Si heats by 2.4~K at 200~mW versus 26~K for a same-size ideal absorber in pure axial rotation with the observed axis in the equatorial plane, an elevenfold difference (black arrow). The green arrow marks lossless SiO$_2$@SiC at zero particle heating.}
\label{fig:coherence}
\end{figure}

Designs that combine a resonant shell with a finite equilibrium tilt precess coherently in the same beam that confines them, as the three-dimensional Brownian dynamics in Fig.~\ref{fig:coherence}a show. All trajectories of the designs in Table~\ref{tab:designs} remained trapped throughout the simulated 0.5-2~s records at the powers shown in Fig.~\ref{fig:coherence}a. At 200~mW, SiO$_2$@Si precesses at 137~Hz with $\Pe_\varphi=2.6$ (95\% interval 1.7-4.3) and a surface rise of only 2.4~K, and each mean period contains $1\pm0.35$ turns. At 20~mW, the lossless SiO$_2$@SiC model reaches 400~Hz, $\Pe_\varphi=9.1$ (8.0-10.8) and $1\pm0.18$ turns per period, at zero particle-induced heating. The absorbing Au@SiO$_2$ reference at 90~mW precesses at 101~Hz and reaches only $\Pe_\varphi=0.28$ with a 21-K surface rise. Movie~S1 shows one trajectory of the SiC rotor at 20~mW and Movie~S2 one of the Si rotor at 200~mW. Additional designs and powers are given in Table~S5 and Fig.~S2.

Fig.~\ref{fig:coherence}b compares SiO$_2$@Si with the ideal absorption benchmark of Eq.~\eqref{eq:bound} at the same diameter (200~nm) and wavelength (1064~nm). For pure axial rotation with the observed axis in the equatorial plane, $D_\varphi=D_r$ and $\Pe_\varphi=\Pe_\mathrm{abs}$. At the estimated SiO$_2$@Si coherence of 2.6, the benchmark gives a 26-K surface rise, about eleven times the calculated 2.4~K. The 95\% interval for $\Pe_\varphi$ includes the drift-dominated benchmark of 2 and corresponds to heating ratios from 7 to 19. Water absorption adds a background that depends on the trap and the incident power. In the trap studied by Peterman et~al., the estimated contribution at 1064~nm is about 1.6~K at 200~mW.\cite{Peterman2003} At 532~nm, bulk water absorption is more than two orders of magnitude weaker than at 1064~nm, making water-background heating negligible at 20~mW.

\subsection{Polarization Readout from the Same Asymmetry}

\begin{figure}[!tp]
\centering
\includegraphics[width=0.95\textwidth]{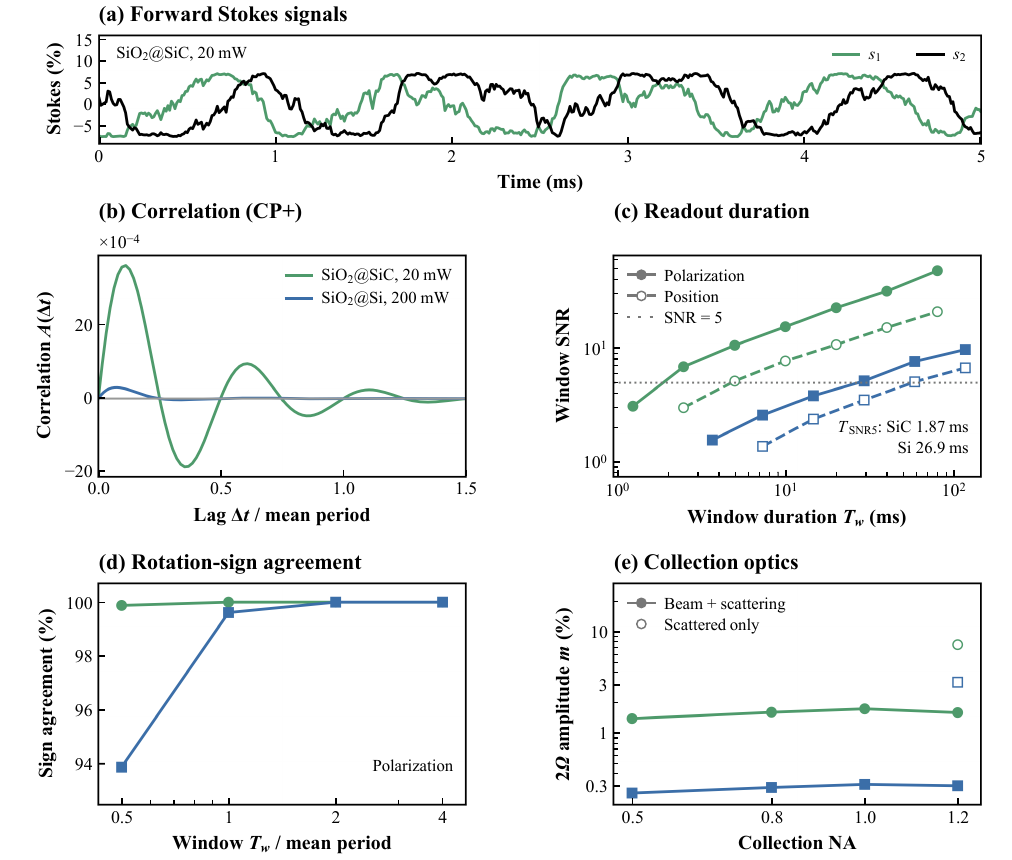}
\caption{Calculated polarization readout of rotation. (a) Forward scattered-light Stokes signals $s_1$ (green) and $s_2$ (black) for one SiO$_2$@SiC trajectory at 20~mW. (b) Lag-antisymmetric correlation $A(\Delta t)$ from 16 trajectories per design under CP$+$ illumination, with lag in mean periods $T_p$. In (b-e), green denotes SiO$_2$@SiC (circles) and blue SiO$_2$@Si (squares). Their powers in (b-d) are 20 and 200~mW, respectively. (c) Single-window SNR for polarization (filled, solid) and shell-center position (open, dashed) from non-overlapping windows. Interpolation to SNR~5 (dotted) gives 1.9~ms for SiC and 27~ms for Si. (d) Fraction of windows matching the full-record correlation sign at its peak lag (7472 SiC half-period windows). The polarization signals in (a-d) use scattered light alone with thermal and orientational noise. Table~S8 treats detector noise separately. (e) Relative $2\Omega$ Stokes amplitude $m$ versus collection NA at 20~mW, at fixed tilts of 80\textdegree\ (SiC) and 125\textdegree\ (Si). Filled symbols include the transmitted beam and open symbols at NA~1.2 show scattered light alone.}
\label{fig:readout}
\end{figure}

The asymmetry that drives the rotation also imprints it on the polarization of light scattered from the trapping beam. As the core precesses beneath the uniform spherical surface, the light behind a linear polarizer is modulated at $2\Omega$, where $\Omega=\langle\dot\varphi\rangle$. Two analyzer pairs, $x/y$ and $\pm45$\textdegree, provide the normalized Stokes signals $s_1=(I_x-I_y)/(I_x+I_y)$ and $s_2=(I_{+45}-I_{-45})/(I_{+45}+I_{-45})$, where $I_j$ is the collected power behind an analyzer along $j$. Their lag-antisymmetric cross-correlation\cite{Pesce2009}
\begin{equation}
A(\Delta t)=\langle\delta s_1(t)\,\delta s_2(t+\Delta t)-\delta s_2(t)\,\delta s_1(t+\Delta t)\rangle
\label{eq:readout}
\end{equation}
carries the direction of rotation, where $\Delta t$ is the lag time, $\delta s_i$ is the mean-subtracted signal and $\langle\cdot\rangle$ is the average over time $t$. Fig.~\ref{fig:readout}a,b shows the two signals, which oscillate at $2\Omega$ with a phase lag, and their correlation. Mirror symmetry implies that its sign reverses with the helicity of the illumination.

In the simulated scattered-light signal, the SiO$_2$@SiC polarization channel reaches a single-window signal-to-noise ratio (SNR) of 5 in 1.9~ms at 20~mW, as shown in Fig.~\ref{fig:readout}c. The direction of rotation is thus resolved in less than one 2.5-ms period, and Fig.~\ref{fig:readout}d shows that 99.9\% of half-period windows already have the same correlation sign as the full record. SiO$_2$@Si reaches SNR~5 in 27~ms at 200~mW. For both designs, the polarization signal emerges sooner than the position signal of the shell center, which is more useful for the plasmonic reference. These values use scattered light alone, with thermal and orientational fluctuations, and all channels are compared in Table~S7 and Fig.~S3. When forward detection also collects the transmitted beam, as shown in Fig.~\ref{fig:readout}e, the relative $2\Omega$ modulation decreases to 1.6\% for SiO$_2$@SiC and 0.31\% for SiO$_2$@Si, compared with 7.5\% and 3.2\% for scattered light alone, and the absolute modulation increases to 0.30 and 0.60~mW at 20 and 200~mW. The transmitted beam preserves the direction information, and the noise budget in Table~S8 indicates that photon noise is small on millisecond windows. Backward detection through the trapping objective avoids the transmitted beam altogether while retaining 4.1\% (SiO$_2$@SiC) and 1.5\% (SiO$_2$@Si) modulation with 66.5~\textmu W and 1.4~mW of collected scattered power (Table~S8).

\subsection{Design Window Set by Confinement and Optical Loss}

\begin{figure}[!tp]
\centering
\includegraphics[width=\textwidth]{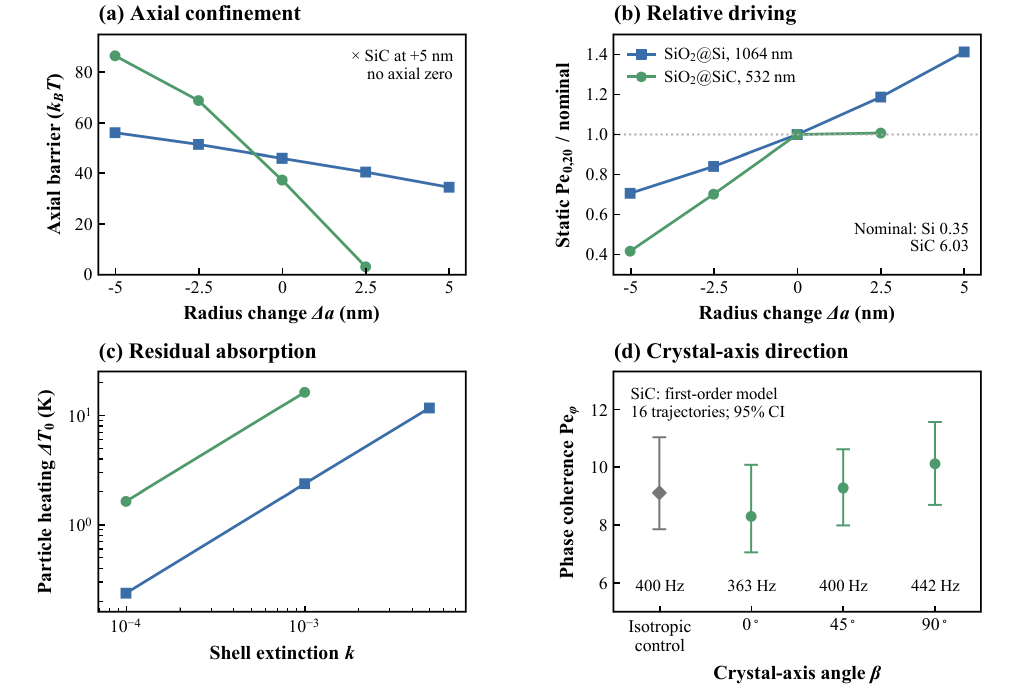}
\caption{Effects of geometry, optical loss, and crystal anisotropy at 20~mW and NA~1.2. (a) Orientation-averaged axial barrier versus radius change $\Delta a$ for SiO$_2$@Si ($a_0=100$~nm, 1064~nm, blue squares) and SiO$_2$@SiC (90~nm, 532~nm, green circles). The core radius and 5-nm minimum wall stay fixed as the displacement changes. SiC loses its axial-force zero at $\Delta a=+5$~nm. (b) Static $\Pe_{0,20}$ along the same radius sweep, normalized to its nominal value (0.35 for Si, 6.03 for SiC). (c) Particle-induced surface rise versus shell extinction coefficient $k$ at the nominal geometries. Lines in (a-c) guide the eye. (d) SiC phase coherence for an isotropic shell (gray diamond) and three crystal-axis angles $\beta=\angle(\hat c,\hat u)$ with first-order birefringence (green circles). Labels give mean frequencies. The 95\% intervals use 16 Brownian trajectories of 0.6~s per condition with common random numbers.}
\label{fig:tolerance}
\end{figure}

Radiation pressure and optical loss set the two edges of the design window. The shell needs scattering strong enough to drive rotation and radiation pressure weak enough to permit axial confinement. For the SiC design, increasing the outer radius from 90 to 92.5~nm lowers the axial barrier from 37 to 3\,$k_BT$ at 20~mW for a torque gain of about 1\%, as shown in Fig.~\ref{fig:tolerance}a,b. At 95~nm, the axial-force zero disappears. Reducing the radius to 87.5~nm instead raises the barrier to 69\,$k_BT$ and retains 70\% of the static drive, so a slightly smaller shell trades moderate torque for stronger confinement. The Si design retains deep axial wells across radius changes of $\pm5$~nm and does not require an ultrathin shell: increasing the minimum wall thickness from 5 to 10-15~nm deepens the axial barrier to 49-52\,$k_BT$ while retaining 69-86\% of the static drive (Table~S11 and Section~S9). Realizing these rotors requires encapsulating an eccentric silica core inside a low-loss high-index shell, building on wet-chemical eccentric core-shell assembly demonstrated for plasmonic cores\cite{Chen2008} combined with conformal deposition and annealing for crystalline or low-defect amorphous Si, or alternative wide-bandgap high-index dielectrics such as TiO$_2$ or GaP.

Low heating depends on a low-loss shell, as shown in Fig.~\ref{fig:tolerance}c. In SiC, raising the shell extinction coefficient $k$ from $10^{-4}$ to $10^{-3}$ increases the surface rise from 1.6 to 16~K at 20~mW. In Si, the torque per kelvin at $k=10^{-3}$ remains 2.3 times the absorption-channel value, and at $5\times10^{-3}$ the advantage falls below 30\%. The order-of-magnitude reduction in heating therefore depends on a Si loss close to that of the adopted crystalline-Si model.

Weak birefringence of the shell changes the precession little. For 4H-SiC,\cite{Wang2013} with the eccentric axis parallel to the beam, where the geometry gives zero spin torque, a transverse crystal axis contributes about 3\% of the geometric torque obtained with a transverse eccentric axis. In the coupled dynamics, the precession frequency and phase coherence for three crystal-axis orientations stay within about $\pm10\%$ of the isotropic-shell values, as shown in Fig.~\ref{fig:tolerance}d, Section~S8, and Fig.~S4.

\section{Conclusions}

A rotational nanoprobe should keep the known hydrodynamic drag of a sphere and add little heat to the fluid that it measures. We have shown that internal eccentricity meets both aims. The scattering torque grows toward the magnetic-dipole resonance of the shell. A finite equilibrium tilt keeps the precession coherent, and radiation pressure and optical loss set the edges of the design window. At equal coherence, SiO$_2$@Si heats its surface by 2.4~K, compared with 26~K for an ideal absorber of the same size in pure axial rotation, and the lossless SiO$_2$@SiC model reaches a phase coherence of 9.1 at 20~mW without generating heat in the particle. Using the same beam to trap, rotate and read out a submicrometer sphere with a uniform outer surface offers a route to robust and reliable measurements of viscosity and torque at the nanoscale with little heating.

\section{Methods}

\textbf{Electromagnetic Model.} Forces, torques and absorbed powers are obtained from the multipole T-matrix of a sphere containing an eccentric spherical inclusion,\cite{Borghese1992,Mishchenko1996} with the Maxwell stress tensor evaluated on an enclosing sphere.\cite{Nieminen2007} The incident field is the Richards--Wolf focus of an aplanatic water-immersion objective,\cite{Richards1959} represented by 4608 plane waves. The refractive index of water is $n_w=1.33$ at 1064~nm and 1.337 at 532~nm. The zero $z^*$ of the orientation-averaged axial force defines the static working point, and the axial barrier is the work against this force from $z^*$ to its next downstream zero, given in units of $k_BT_0$ and written $k_BT$ for short. The T-matrix reproduces analytic limits and agrees with a finite-element solution to within 1\% in force and torque for the benchmark geometry. For a birefringent shell, the torque about the eccentric axis agrees with discrete-dipole calculations to within 2\% for the first-order corrected field and 2.2\% for the linear response used in the trajectories. Sections~S1, S2, S4 and S8 of the Supporting Information give the formulation and the checks.

\textbf{Heating and Hot Brownian Motion.} Steady heat conduction converts the absorbed power into the mean surface rise, with $\kappa_w=0.6$~W\,m$^{-1}$\,K$^{-1}$ for water.\cite{Huber2012} The temperature and viscosity profiles around the particle give the effective temperatures $T_r$ and $T_t$ and the drag coefficients $\gamma_r=8\pi\eta_ra^3$ and $\gamma_t=6\pi\eta_ta$ for rotation and translation, with effective viscosities $\eta_r$ and $\eta_t$.\cite{Rings2010,Chakraborty2011,Rings2012} The background heating of water at 1064~nm, approximately 0.8~K per 100~mW in the cited configuration,\cite{Peterman2003} is treated separately. Section~S3 gives the details.

\textbf{Brownian Dynamics and Readout.} Overdamped Langevin equations for the shell-center position and $\hat u$ are integrated with forces and torques from a surrogate that agrees with direct T-matrix evaluation to within 0.5\% (Si) and 1.5\% (SiC), using 16-32 trajectories of 0.5-2~s per condition. We estimate $D_\varphi$ from half the slope of the mean squared drift-corrected phase increment over lags of 2-10 mean periods $T_p$. We obtain confidence intervals for $\Pe_\varphi$ by resampling trajectories at the full-record mean drift. The SNR of a window of length $T_w$ is the magnitude of the mean of $A$ over non-overlapping windows divided by the standard deviation across windows, and $T_\mathrm{SNR5}$ is the window length at which it reaches 5. Sections~S6 and S7 give the details.

\textbf{Software Preparation.} We used Claude (Anthropic) and Codex (OpenAI) to help check code for the simulations, trajectory analysis and plots. The plotted values and tables come from the numerical models described above and in the Supporting Information.

\section*{ASSOCIATED CONTENT}
\subsection*{Supporting Information}
In this preprint, the Supporting Information follows the main text, and Movies S1 and S2 are provided as ancillary files.
\begin{itemize}
\item Supporting Information (PDF): T-matrix formulation, validation and convergence; focused beam and absorbing designs; thermal model; multipole analysis of the scattering torque; static screen and optical constants; Brownian dynamics of all variants; readout, detection times and instrument model; birefringence of 4H-SiC; tolerance to geometry and materials.
\item Movie S1 (MP4): one Brownian trajectory of SiO$_2$@SiC at 20~mW with the accumulated phase and the forward Stokes signals, 400 times slower than real time.
\item Movie S2 (MP4): the same for SiO$_2$@Si at 200~mW, 160 times slower than real time.
\end{itemize}

\clearpage
\section*{AUTHOR INFORMATION}
\begingroup
\setstretch{1.15}
\subsection*{Corresponding Author}
\begingroup
\small\setstretch{1.15}
\authorentry{Qiang Sun}{\textit{\RmitScience}. Email:~\texttt{qiang.sun@rmit.edu.au}}
\endgroup

\subsection*{Authors}
\begingroup
\small\setstretch{1.15}
\authorentry{Jia Chen}{\textit{\XiamenOptics}}
\authorentry{Xinchen Li}{\textit{\XiamenOptics}}
\authorentry{Wansheng Lin}{\textit{\XiamenOptics}}
\authorentry{Jiyan Zhang}{\textit{\XiamenOptics}}
\authorentry{Jiao Lin}{\textit{\RmitEngineering}}
\authorentry{Kishan Dholakia}{\textit{\AdelaideLight} and \textit{\StAndrewsPhysics}}
\authorentry{Andrew D. Greentree}{\textit{\RmitScience}}
\endgroup

\subsection*{Author Contributions}
J.C., K.D., A.D.G., and Q.S. conceived the study. J.C. and Q.S. developed the methodology and software, performed the formal analysis, and wrote the original draft. Q.S. validated the results. J.C. provided the resources and secured funding. J.C., X.L., W.L., J.Z., and Q.S. curated the data. X.L., W.L., and J.Z. prepared the visualizations. J.L., K.D., A.D.G., and Q.S. supervised the work. J.L. and Q.S. administered the project. All authors contributed to the investigation and reviewed and edited the manuscript.

\subsection*{Funding}
This work was supported by the National Natural Science Foundation of China (62405253), the National Funding Program for Postdoctoral Researchers (GZC20231397), the China Postdoctoral Science Foundation (2023M742914), and the China Postdoctoral Fellowship Program (YJC20250151).

\subsection*{Notes}
The authors declare no competing financial interest.\par
\endgroup

\section*{Acknowledgments}
During the preparation of this manuscript (September to December 2026), we used Claude (Anthropic) and Codex (OpenAI) to help edit and revise the main text and Supporting Information. The authors reviewed all content and take responsibility for it.

\bibliography{refs}

\end{document}


{\Large\bfseries Supporting Information\par}

\bigskip
\textbf{Manuscript Title:} Low-Heating Optical Nanorotation through Internal Eccentricity

\bigskip
{\raggedright\textbf{Authors:} Jia~Chen, Xinchen~Li, Wansheng~Lin, Jiyan~Zhang, Jiao~Lin,
Kishan~Dholakia, Andrew~D.~Greentree, and Qiang~Sun*\par}

\smallskip
{\raggedright\small *Corresponding Author. Email: \texttt{qiang.sun@rmit.edu.au}\par}

\tableofcontents
\clearpage

\noindent The notation, the materials and the default optical conditions are those of the main text. Powers are quoted at the focal plane. In addition to $\Pe_0$, $\Pe_\varphi$ and $\Pe_{\mathrm{rate}}$, we use $\Pe_z=\tau_z/(k_BT_r)$, where $T_r$ is the rotational hot-Brownian temperature. Two-number labels, as used in Tables~\ref{tab:bdall} and \ref{tab:readout}, give $a$/$b$ with a 5-nm minimum wall, except in Section~S4, where they give core radius / displacement at $a = 90$~nm.

\section{T-matrix of the eccentric sphere: validation and convergence}

The optical forces and torques follow from the multipole T-matrix of the particle~\cite{Mishchenko1996,Nieminen2007}, constructed with the formulation for a sphere containing an eccentric spherical inclusion~\cite{Borghese1992}. The T-matrix is constructed in the body frame ($\hat u = \hat z$). The field inside the shell is expanded as regular waves about the shell center plus outgoing waves about the core center. The two sets of waves are linked by axial translation coefficients (scalar coefficients from Gaunt integrals, converted to vector form), and the boundary conditions on the outer sphere close the problem: $T=T_\mathrm{s}+D_\mathrm{out}\,Q\,(I-R_\mathrm{in}Q)^{-1}D_\mathrm{in}$ with $Q=V(-d)\,T_\mathrm{c}\,V(+d)$. Here $T_\mathrm{s}$ is the Mie T-matrix of the shell sphere without the core, and $T_\mathrm{c}$ is the Mie T-matrix of the core in the shell medium. The matrices $D_\mathrm{in}$ and $D_\mathrm{out}$ transmit regular waves into the shell and outgoing waves out of it across the outer surface, and $R_\mathrm{in}$ reflects outgoing shell waves back into the shell at the outer surface. The matrix $V(\pm d)$ translates multipole waves by $\pm d$ along $\hat u$, and $I$ is the identity. With 30 internal and 8-12 external multipole orders, the results change by less than $10^{-8}$ when either order is increased. The linear system is diagonally scaled by the surface amplitudes. Arbitrary orientations follow from Wigner-D rotations~\cite{Mishchenko1996}. For absorbing shells the translation coefficients are evaluated at the complex shell wavenumber. Forces and torques are obtained from the Maxwell stress tensor of the total field on an enclosing sphere~\cite{Nieminen2007}, with a quadrature converged for the retained multipole orders. Table~\ref{tab:tmcheck} lists the checks.

\begin{table}[!tp]
\centering
\caption{Checks of the T-matrix implementation.}
\label{tab:tmcheck}
\small
\begin{tabular}{@{}lc@{}}
\toprule
check & \hd{maximum relative\\deviation} \\
\midrule
plane wave: vector spherical wave expansion, reconstructed $\mathbf{E}$ and $\mathbf{H}$ & $3\times10^{-15}$ \\
axial translation coefficients (regular and outgoing, $n\le12$, $kd = 0.2$) & $2\times10^{-14}$ \\
Wigner-D rotation & $1\times10^{-15}$ \\
homogeneous sphere: axial force vs Mie radiation pressure; $P_\mathrm{sca}$, $P_\mathrm{abs}$ & $7\times10^{-13}$ \\
absorbing sphere in CP light: $\tau_z = P_\mathrm{abs}/\omega$ & $5\times10^{-15}$ \\
index-matched core ($n_c = n_s$) vs Mie sphere & $1\times10^{-16}$ \\
index-matched shell ($n_s = n_w$) vs displaced core sphere: force / torque & $1\times10^{-14}$ / $9\times10^{-13}$ \\
concentric particle ($d = 0$) vs Aden--Kerker coated sphere & $1\times10^{-15}$ \\
lossless particle: $P_\mathrm{abs}/P_\mathrm{ext}$ & $\sim1\times10^{-14}$ \\
reciprocity, $T_{nmp,n'm'p'} = (-1)^{m+m'}T_{n'-m'p',n-mp}$ & $6\times10^{-16}$ \\
complex-index absorbing-shell T-matrix: reciprocity & $7\times10^{-16}$ \\
truncation: $N_\mathrm{int}$ 10$\to$60, $N_\mathrm{ext}$ 8$\to$14, radius of the stress sphere & $<1\times10^{-8}$ \\
\bottomrule
\end{tabular}
\end{table}

The multipole solution converges readily for the 5-nm wall. The limit points of the image series for the geometry with $a/b/d=90/60/25$~nm lie 53 and 152~nm from the shell center. The convergence ratio is therefore about 0.6, and 30 internal orders suffice. For the SiC thin shell at 532~nm, increasing $N_\mathrm{ext}$ from 10 to 14 and the beam quadrature from $48\times96$ to $64\times128$ plane waves leaves all reported digits unchanged, and $P_\mathrm{abs}/P_\mathrm{ext} \approx 10^{-15}$ for the lossless shell.

The T-matrix also agrees with an independent finite-element solution. For this check, we re-evaluated the TiO$_2$@SiO$_2$ configuration shown by Sun et al.~\cite{Sun2021} in their Fig.~2b (TiO$_2$ core, $n = 2.17$, in a SiO$_2$ shell, $n = 1.46$; $a/b/d=90/60/25$~nm; water; 532~nm; $x$-polarized Gaussian beam with $w_0 = 1$~\textmu m, 20~mW, shell center at the focus, $\hat u = \hat x$). The T-matrix gives $F_z = 2.3110\times10^{-13}$~N and a torque about $y$ of $\tau_y = -4.0853\times10^{-21}$~N\,m. A refined finite-element solution evaluated on two integration surfaces gives $F_z = 2.3019$ and $2.2934\times10^{-13}$~N and $\tau_y = -4.0634$ and $-4.0623\times10^{-21}$~N\,m. The T-matrix-to-finite-element ratios are 1.004-1.008 for $F_z$ and 1.005-1.006 for $\tau_y$.

The same configuration shows how the earlier linearly polarized working point differs from the present designs. In that configuration, the torque is conservative: the orientation potential has a single minimum $\approx2\,k_BT$ deep, and its circulation around closed orientation loops vanishes to $10^{-15}\,k_BT$. The axial torque is zero for linear polarization, $\tau_z = 0$. The orientation-averaged axial force is positive at all $z$ between $-2$ and $4$~\textmu m, so that the beam pushes the particle downstream throughout this range. At this linearly polarized working point, dividing the torque by the rotational drag gives an instantaneous reorientation rate at a specified orientation, and the particle aligns toward the potential minimum. 

\section{Focused beam and trapping of the absorbing designs}

For the absorption-dominated eccentric-core designs, $|\tau_z|\omega/P_\mathrm{abs}=1.001$-1.011 for the total T-matrix torque, and concentric absorbers give unity. This comparison tests the absorption-channel approximation used in the main text.

\paragraph{Richards--Wolf field.} The focus is the Debye integral of an aplanatic water-immersion objective~\cite{Richards1959} with Gaussian pupil apodization $\exp[-\sin^2\vartheta/(f^2\sin^2\vartheta_\mathrm{max})]$ and the aplanatic factor $\sqrt{\cos\vartheta}$, where $\vartheta$ is the polar angle of a plane-wave component, $\sin\vartheta_\mathrm{max}=\mathrm{NA}/n_w$ and $f$ is the filling factor. The integral is evaluated as a quadrature over plane waves (48 Gauss--Legendre points in $\cos\vartheta$, 96 azimuths)~\cite{Novotny2012}, and the beam power is normalized in the focal plane. The multipole coefficients of each plane wave about an arbitrary center are analytic. The same list of 4608 plane waves is used in the discrete-dipole calculations of Section~\ref{sec:biref}. The power within $r < 6$~\textmu m of the focal plane is 19.89 (19.90)~mW for a nominal 20~mW. Doubling the quadrature changes the multipole coefficients by $4\times10^{-14}$. The $1/e^2$ radius of $S_z$ in the focal plane is 0.405~\textmu m (NA~1.2) and 0.490~\textmu m (NA~1.0).

\paragraph{Absorbing designs.} Table~\ref{tab:absfull} lists all ten absorbing designs and the lossless TiO$_2$-core reference. Forces are averaged over 72 orientations, and the one-dimensional axial barrier is integrated from $z^*$ to the first downstream point where the averaged $F_z$ changes sign again. In the NA~1.2 focus, the absorbing designs reach $\Pe_0=2$ at 19-347~mW with axial barriers of 27-366\,$k_BT$. Including the hot-Brownian $T_r$ raises the power for $\Pe_z=2$ to 20-367~mW. In the NA~1.0 focus, the barriers at $\Pe_0=2$ are 21-341\,$k_BT$ at 31-512~mW. At equal power, the NA~1.0 axial barriers are 0.47-0.63 times those with NA~1.2. With NA~1.0 at 20~mW, the lossless reference has a barrier of 21.0\,$k_BT$, and the TiO$_2$ core with $\varepsilon'' = 0.02$ has 19.3\,$k_BT$ and $\Pe_{0,20} = 0.289$. All screened particles retain a zero crossing of the axial force. For the TiO$_2$ core with $\varepsilon'' = 0.02$, filling factors 0.6, 0.8, 1.0 and 1.5 give barriers of 16.0, 27.9, 35.1 and 41.1\,$k_BT$ and $\Pe_{0,20} = 0.298$, 0.402, 0.448 and 0.481. Underfilling therefore weakens the axial barrier more than the axial torque. Scaling the particle to $a = 75$ and 100~nm gives barriers of 22.9 and 43.3\,$k_BT$ and $\Pe_{0,20} = 0.253$ and 0.621, consistent with $\Pe_0/\Delta T_0 \propto a$ for the absorption channel.

\begin{table}[!tp]
\centering
\caption{Absorbing designs ($a = 90$~nm, silica shell with $n_s = 1.45$; TiO$_{2-x}$ core of radius 60~nm with $\varepsilon = 2.07^2 + i\varepsilon''$; Au core with $\varepsilon = -48.5 + 3.62i$; core displacement leaving a 5-nm wall; 1064~nm, NA~1.2, fill~1, CP+). $\Pe_{0,20}$ and $\Pe_0$ use $T_0$; $\ell$ is the orbit radius of the shell center about the optical center (shell center at $-\ell\hat u$ for $\hat u\perp z$, so $\ell>0$ places the optical center on the core side). The last column gives the power for $\Pe_z = 2$ with the rotational hot-Brownian temperature.}
\label{tab:absfull}
\small\setlength{\tabcolsep}{4pt}
\begin{tabular}{@{}lccccccc@{}}
\toprule
design & \hd{$z^*$\\(\textmu m)} & \hd{barrier$_{20}$\\($k_BT$)} & $\Pe_{0,20}$ & \hd{$\Delta T_0$ per\\20~mW (K)} & \hd{$\ell$\\(nm)} & \hd{at $\Pe_0 = 2$: $P$ /\\barrier ($k_BT$)} & \hd{$P$ for $\Pe_z = 2$\\(hot Brownian)} \\
\midrule
TiO$_2$, lossless & 0.124 & 36.9 & 0.0013 & 0 & 14.5 & $\approx$30~W / -- & -- \\
TiO$_2$, $\varepsilon'' = 0.01$ & 0.133 & 36.0 & 0.226 & 2.41 & 14.5 & 177~mW / 319 & 188~mW \\
TiO$_2$, $\varepsilon'' = 0.02$ & 0.142 & 35.1 & 0.448 & 4.80 & 14.5 & 89~mW / 157 & 94~mW \\
TiO$_2$, $\varepsilon'' = 0.03$ & 0.151 & 34.3 & 0.669 & 7.17 & 14.5 & 60~mW / 102 & 63~mW \\
TiO$_2$, $\varepsilon'' = 0.05$ & 0.170 & 32.5 & 1.104 & 11.8 & 14.5 & 36~mW / 59 & 38~mW \\
TiO$_2$, $\varepsilon'' = 0.1$ & 0.216 & 28.5 & 2.149 & 23.1 & 14.5 & 19~mW / 27 & 20~mW \\
Au, $b = 20$~nm & 0.069 & 21.1 & 0.115 & 1.23 & 11.9 & 347~mW / 366 & 367~mW \\
Au, $b = 25$~nm & 0.090 & 23.6 & 0.241 & 2.57 & 18.2 & 166~mW / 196 & 176~mW \\
Au, $b = 30$~nm & 0.121 & 26.7 & 0.443 & 4.73 & 23.6 & 90~mW / 120 & 95~mW \\
Au, $b = 35$~nm & 0.162 & 30.0 & 0.744 & 7.92 & 27.0 & 54~mW / 81 & 57~mW \\
Au, $b = 40$~nm & 0.217 & 32.7 & 1.154 & 12.3 & 28.5 & 35~mW / 57 & 37~mW \\
\bottomrule
\end{tabular}
\end{table}

\paragraph{Comparison with a weakly focused beam.} The axial trapping of these particles depends on the focus. Preliminary calculations used a finite plane-wave-expansion (PWE) beam whose angular spectrum is that of a Gaussian beam with $w_0 = 0.6$~\textmu m. Its divergence corresponds to NA~$\approx0.55$, and its power-weighted rms NA is 0.40, compared with 0.70 for NA~1.2 and 0.59 for NA~1.0 at fill~1. With that beam, the same particles were only weakly trapped, with axial barriers of 0.5-6\,$k_BT$ at 20~mW. The crosses in Fig.~2b of the main text show the barrier of that beam at the power needed for $\Pe_0 = 2$. By comparison, the realistic objective field gives a 37\,$k_BT$ axial barrier at 20~mW for the lossless reference. Conclusions about axial trapping therefore depend on using the realistic focus, whereas the absorption-channel benchmark, Eq.~(3) of the main text, is independent of beam parameters within its stated assumptions.

\section{Thermal model and hot Brownian motion}

Steady heat conduction with a uniformly heated eccentric core is solved with a two-center Legendre expansion of 40 orders. The thermal conductivities are $\kappa_s = 1.4$ for the silica shell~\cite{Cahill1987}, $\kappa_w = 0.6$ for water~\cite{Huber2012}, and $\kappa_c = 8$ and 310~W\,m$^{-1}$\,K$^{-1}$ for the TiO$_2$ and Au cores. Setting $\kappa_c = 3$~W\,m$^{-1}$\,K$^{-1}$ changes $\Delta T_1/\Delta T_0$ of the TiO$_2$ design only from 0.171 to 0.182. The solution reproduces the concentric analytic result and the point-source dipole ratio $3d\kappa_w/[a(\kappa_s+2\kappa_w)]$ to numerical precision and is converged between 20 and 60 orders. The eccentric source adds a dipolar surface term $\Delta T_1$ to the mean rise $\Delta T_0$ of the main text, which is independent of where the heat is released.

The temperature field $T(r)$ and the local viscosity $\eta(r)$ at distance $r$ from the particle center define the hot-Brownian parameters~\cite{Rings2010,Chakraborty2011,Rings2012}. The rotational drag coefficient follows from $1/\gamma_r = (3/8\pi)\int_a^\infty dr/[\eta(r)r^4]$, which defines the effective rotational viscosity $\eta_r=\gamma_r/(8\pi a^3)$. The rotational temperature $T_r$ is the $\eta^{-1}r^{-4}$-weighted mean temperature, which is $T_r \simeq T_0 + \tfrac34\Delta T_0$ to first order~\cite{Rings2012}. The translational temperature is weighted by the Stokes-flow dissipation and is, to first order, $T_t \simeq T_0 + \tfrac{5}{12}\Delta T_0$~\cite{Chakraborty2011}, which we reproduce numerically. The viscosity of water is described by a Vogel--Fulcher--Tammann fit, $\eta=2.414\times10^{-5}\times10^{247.8/(T-140\,\mathrm{K})}$~Pa\,s (0.890~mPa\,s at 298.15~K), which agrees with the international formulation~\cite{Huber2009} to within 1\% between 25 and 90~\textdegree C. The heating benchmark of the main text uses the full rotational integral, and the Brownian dynamics use the first-order rotational values, which differ from the full evaluation by less than 0.7\% in $\eta_r$ and 0.4~K in $T_r$. Table~\ref{tab:thermal} lists the values at 90~mW for representative absorbing designs.

\begin{table}[!tp]
\centering
\caption{Particle-induced heating and hot-Brownian parameters at 90~mW (1064~nm, NA~1.2, CP+; bulk-water absorption excluded). $\Pe_0=\tau_z/(k_BT_0)$; $\Pe_z=\tau_z/(k_BT_r)$; $\Omega_z$: axial-torque rate with the hot-Brownian viscosity.}
\label{tab:thermal}
\small\setlength{\tabcolsep}{3.5pt}
\begin{tabular}{@{}lcccccccc@{}}
\toprule
design & \hd{$P_\mathrm{abs}$\\(\textmu W)} & \hd{$\Delta T_0$\\(K)} & \hd{$\Delta T_1$\\/$\Delta T_0$} & \hd{hot / cold\\spot (\textdegree C)} & \hd{$T_t$ / $T_r$\\(K)} & \hd{$\eta_r$\\(mPa\,s)} & \hd{$\Pe_0$ /\\$\Pe_z$} & \hd{$\Omega_z$\\(rad/s)} \\
\midrule
TiO$_2$, $\varepsilon'' = 0.02$ & 14.6 & 21.6 & 0.171 & 51.3 / 43.6 & 307.1 / 314.7 & 0.636 & 2.02 / 1.91 & 712 \\
TiO$_2$, concentric & 14.8 & 21.8 & 0 & 46.8 & 307.2 / 314.8 & 0.634 & 2.03 / 1.92 & 720 \\
Au, $b = 30$~nm & 14.4 & 21.3 & 0.404 & 65.2 / 40.7 & 307.0 / 314.4 & 0.639 & 1.99 / 1.89 & 701 \\
Au, concentric & 15.2 & 22.4 & 0 & 47.4 & 307.5 / 315.3 & 0.629 & 2.09 / 1.98 & 747 \\
\bottomrule
\end{tabular}
\end{table}

The Au core lies 5~nm from the surface and raises the local surface temperature rise to 1.89 times its mean value ($\approx65$~\textdegree C at 90~mW). The reduced viscosity makes the axial-torque rate $\Omega_z=\tau_z/\gamma_r$ about 40\% faster than a room-temperature estimate. The same reduction accelerates $D_r$ equally, so their ratio $\Pe_z$ depends only on $T_r$. For a tilted rotor, the winding rate also contains the transverse-torque term of Eq.~(4) of the main text. Self-thermophoretic forces are not included in the dynamics; for the strongly heated Au@SiO$_2$ reference, the 24.5-K surface temperature difference across the sphere would add an extra thermal perturbation that is absent or negligible in the low-heating scattering designs.

\section{Scattering torque: location of the high index and multipole origin}

Unless stated otherwise, all values in this section are orientation averages at 1064~nm for $a = 90$~nm, with the torque of each particle evaluated at its own $z^*$.
\begin{itemize}
\item \emph{Silica shell, eccentric high-index core} (core $b/d=60/25$~nm): $\Pe_{0,20} = 1.3\times10^{-3}$ ($n_c = 2.07$), $7.0\times10^{-3}$ ($n_c = 3.56$) and $7.6\times10^{-3}$ ($n_c = 4.0$); a lossless metallic core ($\varepsilon = -48.5$; $b/d=45/40$~nm) gives $2.1\times10^{-2}$. Reaching the static axial-torque ratio $\Pe_0 = 1$ would need about 1~W for the metallic core and 2.6-15~W for the dielectric cores.
\item \emph{High-index shell, eccentric core with the refractive index of water} (core $b/d=60/25$~nm): $\Pe_{0,20} = 0.038$ ($n_s = 2.5$), 0.121 (3.1, GaP), 0.240 (3.56, Si) and 0.440 (4.0); Si shells with $a = 100$ and 110~nm give 0.64 and 1.62, respectively. For uniformly distributed orientations, the $a = 90$~nm Si shell reaches the static axial-torque ratio $\Pe_0 = 1$ at 83~mW.
\item \emph{Checks}: results are unchanged for $N_\mathrm{int} = 20$-40 and $N_\mathrm{ext} = 8$-12; concentric controls give zero torque; $P_\mathrm{abs}/P_\mathrm{ext} = 6\times10^{-15}$ for lossless shells; $\tau_z(\hat u = \hat x) = \tau_z(\hat u = \hat y)$ and $\tau_z \propto \sin^2\theta$.
\item \emph{Absorption}: the crystalline-Si model~\cite{Green2008} with the adopted value $k=10^{-4}$ absorbs 0.12~\textmu W at 20~mW in the $a = 90$~nm $n_w$@Si design of the second item ($\Delta T_0 \approx 0.18$~K) and adds about 7\% to the orientation-averaged $\tau_z$ (5\% for $\hat u\perp z$), so that $\Pe_0/\Delta T_0 \approx 1.4$~K$^{-1}$, 15 times the absorption-channel benchmark for $a = 90$~nm (0.093~K$^{-1}$). A shell loss of $k = 5\times10^{-3}$, fifty times the adopted crystalline-Si value, heats this design by about 9~K per 20~mW and returns it to heating-driven spin.
\item \emph{Alignment}: the same asymmetry aligns $\hat u$. Large cores ($b \approx 2a/3$) point upstream ($\theta^* = 180$\textdegree), which suppresses observable transverse motion. For the $a = 100$~nm $n_w$@Si particle, the static axial-torque ratio weighted by the Boltzmann distribution of the tilt is 0.46, 0.98 and 1.33 at 20, 90 and 200~mW. It grows sublinearly as alignment increases, whereas a uniform orientation average would grow linearly. Several other geometries (core $b/d=30/55$ and 45/40~nm; $n_s = 4.0$; $a = 110$~nm) have tilted equilibria ($\theta^* \approx 115$-150\textdegree) and a weighted ratio that grows almost linearly with power. The dynamical counterparts, $\Pe_\varphi$ and $\Pe_{\mathrm{rate}}$, are reported in Section~S6.
\end{itemize}

\begin{figure}[!tp]
\centering
\includegraphics[width=\textwidth]{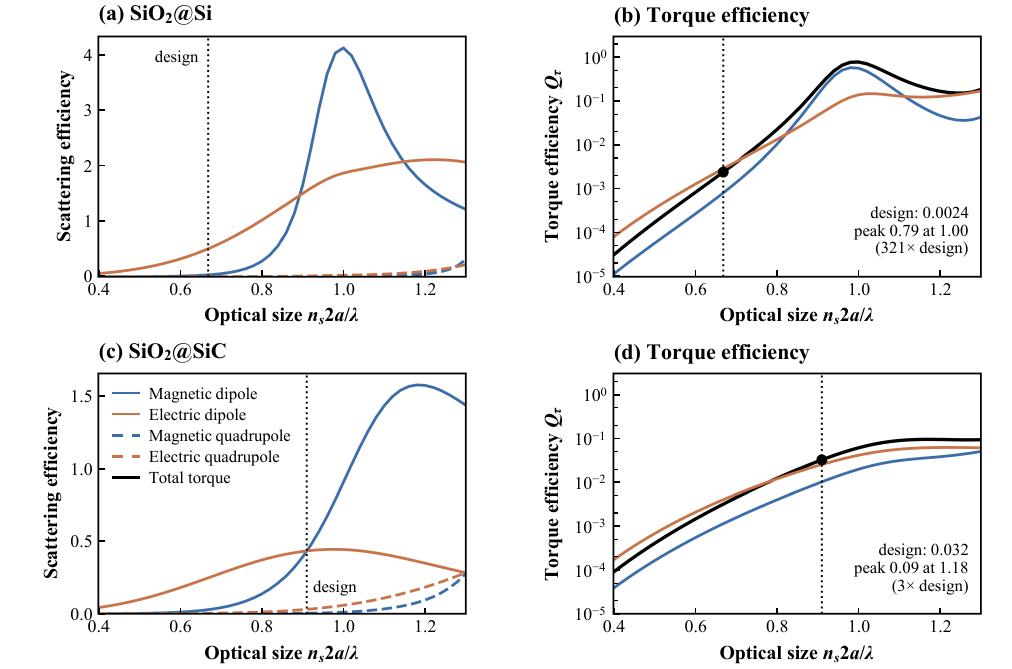}
\caption{Multipole origin of the scattering torque for the two silica-core designs in a CP plane wave along $z$ ($\hat u\perp z$, lossless shells, fixed indices). The horizontal axis is the shell optical size $n_s\,2a/\lambda$. (a, c) Scattering efficiencies for SiO$_2$@Si ($a/b/d=100/50/45$~nm, $n_s=3.56$) and SiO$_2$@SiC ($90/70/15$~nm, $n_s=2.69$), respectively. Blue and orange denote magnetic and electric channels, with solid lines for dipoles and dashed lines for quadrupoles. (b, d) Torque efficiency $Q_\tau=\tau_z\omega/(I\pi a^2)$ on a logarithmic scale, showing the total (black) and both dipole contributions. Dotted vertical lines mark the design points. Labels give $Q_\tau$ at each design point (black dot) and peak.}
\label{fig:spectral}
\end{figure}

\paragraph{Size scan and multipole decomposition.} We illuminate the two silica-core designs with a CP plane wave ($\hat u\perp\hat k$, lossless shells) and scan the shell optical size $x=n_s\,2a/\lambda$ at fixed indices. Fig.~\ref{fig:spectral} shows the results. The scattered power is resolved into multipole channels (TE: magnetic, TM: electric), and the axial torque into outgoing multipole channels~\cite{Marston1984}, $\tau_z=\omega^{-1}\sum_{n,m,\mathrm{TE/TM}} m\,(|c^\mathrm{in}_{nm}|^2-|c^\mathrm{out}_{nm}|^2)$, which reproduces the Maxwell-stress torque to $10^{-10}$. Here $n$ and $m$ are the multipole degree and order. The incoming and outgoing amplitudes $c^\mathrm{in}_{nm}=q^\mathrm{inc}_{nm}/2$ and $c^\mathrm{out}_{nm}=q^\mathrm{inc}_{nm}/2+q^\mathrm{sca}_{nm}$ are formed from the incident and scattered multipole coefficients $q^\mathrm{inc}_{nm}$ and $q^\mathrm{sca}_{nm}$, normalized so that their squared moduli give power. For SiO$_2$@Si the torque efficiency $Q_\tau=\tau_z\omega/(I\pi a^2)$ has a sharp maximum of 0.79 at $x=1.00$, where the magnetic-dipole scattering of the particle also peaks. The magnetic-dipole resonances of the homogeneous Si sphere and the concentric particle lie at $x=0.96$ and 0.98. The magnetic-dipole channel carries 72\% of the torque at the maximum. The design point ($x=0.67$, $\lambda=1064$~nm) lies on the long-wavelength tail, where $Q_\tau=0.0024$, about 320 times below the peak. For the thin SiC shell, the large silica core shifts the magnetic-dipole resonance to $x\approx1.18$, where $Q_\tau$ reaches 0.094. The design point ($x=0.91$) is within a factor of three of this maximum.

At the design points the two dipolar channels together carry 110-155\% of the torque. The excess is canceled mainly by a quadrupole channel that radiates more angular momentum than it receives (the electric quadrupole in the focus; under plane-wave illumination, the electric quadrupole for SiO$_2$@SiC and the magnetic quadrupole for SiO$_2$@Si), and higher orders contribute less than 20\%. How the dipolar share splits depends on the illumination. In the NA~1.2 focus it is 122\% magnetic and 23\% electric dipole for SiO$_2$@Si (electric quadrupole $-82\%$) and 51\% and 70\% for SiO$_2$@SiC ($-30\%$), whereas under plane-wave illumination the electric dipole dominates for both. A particle with a high-index core in a low-index shell lies far from a comparable resonance at these sizes, which explains the weak torques listed in the first item above.

\section{Static screen of seven material combinations}
\label{sec:materials}

Table~\ref{tab:screen} summarizes the static screen of 58 geometries in seven material combinations (1064~nm: Au@SiO$_2$, air@Si, $n_w$@Si, SiO$_2$@Si; 532~nm: air@SiC, $n_w$@SiC, SiO$_2$@SiC). The calculations use the following refractive indices: water 1.33 (1064~nm) and 1.337 (532~nm); crystalline-Si model $3.56 + 10^{-4}i$; SiO$_2$ 1.45 (1064~nm) and 1.461 (532~nm); Au $\varepsilon = -48.5 + 3.62i$; SiC 2.69, an isotropic value close to the orientation average of 4H-SiC discussed in Section~\ref{sec:biref}. Most geometries have a 5-nm minimum wall.

\paragraph{Silicon optical inputs.} The adopted Si constants are close to, and slightly more absorbing than, an interpolation of the 300-K bulk data of Green~\cite{Green2008}. Table~1 of that reference gives $n=3.553$, $\alpha=11.1$~cm$^{-1}$ at 1.06~\textmu m and $n=3.550$, $\alpha=8.0$~cm$^{-1}$ at 1.07~\textmu m, with $\alpha=4\pi k/\lambda$. Linear interpolation to 1.064~\textmu m gives $n=3.5518$ and $\alpha=9.86$~cm$^{-1}$, or $k\approx8.35\times10^{-5}$. The adopted real index is about 0.23\% higher and the extinction coefficient about 20\% higher. The reported absorbing-Si results, including the 0.24-K surface rise of the silica-core design at 20~mW, use $3.56+10^{-4}i$. A first-order interpolation of the shell-index and loss variations of Section~\ref{sec:tol} indicates that the interpolated constants would lower this surface rise to about 0.20~K per 20~mW and reduce $\Pe_{0,20}$ by about 3\%. The adopted constants therefore slightly overstate the heating.

\begin{table}[!tp]
\centering
\caption{Static screen at 20~mW (NA~1.2, fill~1, CP+; optical force, torque and absorbed power scale linearly with power). $\Pe_{0,20}$ is the static axial-torque ratio at the bath temperature; the dynamical precession measures are listed in Table~\ref{tab:bdall}. Modulation: $2\Omega$ polarization modulation of the forward-scattered light behind a linear polarizer, $\hat u\perp z$, with the far field projected onto the laboratory $x$ axis as in Table~\ref{tab:pol}.}
\label{tab:screen}
\small\setlength{\tabcolsep}{3.5pt}
\begin{tabular}{@{}lccccccc@{}}
\toprule
family & \hd{$\lambda$\\(nm)} & trapped & \hd{barrier$_{20}$\\($k_BT$)} & $\Pe_{0,20}$ & \hd{$\Delta T_0$ per\\20~mW} & \hd{$\ell$\\(nm)} & \hd{$2\Omega$\\modulation} \\
\midrule
Au@SiO$_2$ ($b = 25$-40~nm) & 1064 & 4/4 & 24-33 & 0.24-1.15 & 2.6-12~K & 18 to 28 & 0.3-0.6\% \\
air@Si & 1064 & 9/9 & 38-84 & 0.04-0.85 & $\approx$0.2~K & $-1$ to $-12$ & 1.1-6.0\% \\
$n_w$@Si & 1064 & 9/9 & 38-81 & 0.04-0.69 & $\approx$0.2~K & $-1$ to $-10$ & 0.9-5.1\% \\
SiO$_2$@Si & 1064 & 9/9 & 38-79 & 0.04-0.63 & $\approx$0.2~K & $-1$ to $-9$ & 0.8-4.8\% \\
air@SiC & 532 & 2/9 & 37 (0.5)$^a$ & 2.9-9.1 & 0$^b$ & $-7$ to $-18$ & 4.7-12\% \\
$n_w$@SiC & 532 & 1/9 & 42 & 7.1 & 0$^b$ & $-13$ & 8.6\% \\
SiO$_2$@SiC & 532 & 1/9 & 37 & 6.0 & 0$^b$ & $-11$ & 7.3\% \\
\bottomrule
\end{tabular}

\par\smallskip
\parbox{\linewidth}{\footnotesize $^a$ The second trapped air@SiC geometry has an axial barrier of only 0.5\,$k_BT$. $^b$ These entries use an isotropic, lossless shell ($k=0$) and exclude water-background heating. The sensitivity to residual loss is reported in Section~\ref{sec:tol}.}
\end{table}

For Si shells, large cores ($b \approx 2a/3$) align upstream ($\theta^* = 180$\textdegree), whereas medium cores ($b \approx a/2$, 5-nm wall) have tilted equilibria ($\theta^* \approx 125$-135\textdegree). Cores with the refractive index of air, of water ($n_w$) or of silica differ by less than about 30\%. Silica gives the weakest torque and is the most practical filling. Four of the 27 SiC geometries in this screen are axially trapped. At 532~nm the high-index shell scatters 12-18\% of the incident power, and radiation pressure pushes the other geometries out of the focus. The shell with $a/b/d=90/70/15$~nm is the only geometry with a substantial axial barrier for all three core fillings.

\section{Brownian dynamics}

\paragraph{Surrogate.} We tabulate the optical forces, torques and absorbed power on a position grid with 25-nm spacing. For the absorbing designs the grid covers $|x|,|y|\leq0.4$~\textmu m and $-0.4\leq z\leq0.8$~\textmu m. For the Si and SiC shells it covers $|x|,|y|\leq0.3$~\textmu m and $|z-z_0|\leq0.4$~\textmu m, where $z_0$ is the initial axial position at the static working point. At each grid point, we fit them over 72 orientations with real spherical harmonics of degree $\le4$ in $\hat u$. The transverse dependence uses the fourfold symmetry of the CP focus. Relative to direct T-matrix evaluations at 12 random positions and orientations, the maximum errors are 0.43\% of the largest force, 0.47\% of the largest torque and 0.23\% of $P_\mathrm{abs}$ for the absorbing designs. The maximum errors are 0.5\% for the Si designs and 1.5\% for the SiC designs, which have a tighter focus at 532~nm.

\paragraph{Integration.} We integrate the overdamped Langevin equations for the shell center and $\hat u$ with the Euler--Maruyama scheme~\cite{Kloeden1992,Volpe2013}. Because the outer boundary is strictly spherical, Stokes translation and rotation decouple about the shell center, and the gravitational/buoyancy torque from internal mass eccentricity ($\lesssim1\times10^{-24}$~N\,m, below $10^{-3}\,k_BT$) is negligible. Translation uses $T_t$, $\eta_t$ and rotation uses $T_r$, $\eta_r$, evaluated at $\Delta T_0$ as described in Section~S3. The time step is 0.4-2~\textmu s (the transverse relaxation time is 72-99~\textmu s for the absorbing designs). Each case uses 16-32 trajectories of 0.5-2~s. We count an escape at the first integration step when the shell center lies outside the grid and then hold its position fixed. The phase and single-window readout analyses discard the first 20~ms of each surviving trajectory. The separate torque and position analysis of the absorbing designs discards the first 50~ms. The precession rate is the mean winding rate $\langle\dot\varphi\rangle$ of the azimuth of $\hat u$. It agrees to within 1-2\% with Eq.~(4) of the main text, evaluated term by term. We estimate $D_\varphi$ as half the fitted slope of the mean squared phase increment $\langle[\varphi(t+\Delta t)-\varphi(t)-\langle\dot\varphi\rangle\Delta t]^2\rangle$ versus lag $\Delta t$ over 2-10 mean periods, averaging over all start times and surviving trajectories. For the 95\% interval of $\Pe_\varphi$, we resample whole trajectories with replacement 200 times and refit $D_\varphi$ with the full-sample drift $\langle\dot\varphi\rangle$ held fixed. Dividing $|\langle\dot\varphi\rangle|$ by the 97.5th and 2.5th percentiles of the resampled $D_\varphi$ estimates gives the lower and upper limits, respectively~\cite{Efron1993}. For pure axial spin with the observed axis confined to the equatorial plane, $D_\varphi=D_r$ and $\Pe_\varphi=\Pe_z$. At 1064~nm and $\Pe_\varphi\simeq2.6$, the 200-nm-diameter ideal absorber in Fig.~5b of the main text requires a surface rise of 26~K, compared with 2.4~K for SiO$_2$@Si of the same diameter. The corresponding turn-to-turn scatter is $\sigma_\varphi=1/\sqrt{\pi\Pe_\varphi}$. In all runs, $1/(\pi\sigma_\varphi^2)$ computed from the measured $\sigma_\varphi$ agrees with $\Pe_\varphi$ to within 12\%.

\begin{table}[!tp]
\centering
\caption{Brownian dynamics of the high-index variants and the absorbing reference (16 trajectories of 0.5-1~s each; Au@SiO$_2$: 32 of 2~s). SiC dynamics use an isotropic, lossless index $n_s=2.69$ (so particle-induced $\Delta T_0=0$, excluding water background). $f$: mean precession frequency; tilt: most probable tilt of $\hat u$ (10\textdegree\ bins; for SiO$_2$@SiC the 85\textdegree\ mode sits slightly closer to 90\textdegree\ than the static $z^*$ minimum of 80\textdegree\ owing to the $\sin\theta$ solid-angle weight, axial excursions and bin centering); $\Pe_\varphi$: phase coherence (95\% interval); $D_\varphi/D_r$: phase diffusion relative to rotational diffusion; turns: standard deviation of the turns per mean period / fraction of periods with net backward rotation; orbit: magnitude of the transverse orbit radius fitted from the trajectories, $|\langle x\,u_x\rangle|/\langle u_x^2\rangle$ with $x$ the shell-center displacement from its mean, the dynamical counterpart of the static $\ell$ for $\hat u\perp z$ defined in Section~S2.}
\label{tab:bdall}
\scriptsize\setlength{\tabcolsep}{3pt}
\begin{tabular}{@{}lcccccccccc@{}}
\toprule
design & \hd{$\lambda$ (nm),\\$P$ (mW)} & $\Delta T_0$ & \hd{escaped} & tilt & \hd{$f$\\(Hz)} & $\Pe_{\mathrm{rate}}$ & $\Pe_\varphi$ & $D_\varphi/D_r$ & \hd{turns /\\bwd} & orbit \\
\midrule
Au@SiO$_2$, $b = 30$ & 1064, 90 & 21~K & 0/32 & 35\textdegree$^a$ & 101 & 1.7 & 0.28 (0.26-0.32) & 6.1 & $\pm$1.04 / 16\% & 24~nm \\
air@Si 100/50 & 1064, 90 & 1.1~K & 0/16 & 125\textdegree & 78 & 2.6 & 1.14 (0.93-1.41) & 2.3 & $\pm$0.53 / 3\% & $\approx0$ \\
air@Si 100/50 & 1064, 200 & 2.4~K & 0/16 & 125\textdegree & 178 & 5.8 & 3.8 (2.9-4.9) & 1.5 & $\pm$0.31 / 0\% & $\approx0$ \\
SiO$_2$@Si 100/50 & 1064, 90 & 1.1~K & 0/16 & 125\textdegree & 59 & 2.0 & 0.83 (0.65-1.07) & 2.4 & $\pm$0.62 / 5\% & $\approx0$ \\
SiO$_2$@Si 100/50 & 1064, 200 & 2.4~K & 0/16 & 125\textdegree & 137 & 4.5 & 2.6 (1.7-4.3) & 1.7 & $\pm$0.35 / 0\% & $\approx0$ \\
$n_w$@Si 100/67$^b$ & 1064, 200 & 2.3~K & 0/16 & 155\textdegree & 249 & 8.1 & 0.38 (0.30-0.49) & 21 & $\pm$0.95 / 14\% & 1~nm \\
$n_w$@SiC 90/70 & 532, 20 & $0$ & 0/16 & 85\textdegree & 484 & 12.0 & 11.3 (10.3-12.9) & 1.06 & $\pm$0.17 / 0\% & 15~nm \\
air@SiC 90/70 & 532, 20 & $0$ & 0/16 & 75\textdegree & 634 & 15.8 & 11.0 (9.4-12.8) & 1.4 & $\pm$0.17 / 0\% & 25~nm \\
SiO$_2$@SiC 90/70 & 532, 20 & $0$ & 0/16 & 85\textdegree & 400 & 10.0 & 9.1 (8.0-10.8) & 1.10 & $\pm$0.18 / 0\% & 12~nm \\
$n_w$@SiC 90/70$^c$ & 532, 5 & $0$ & 4/16 & 85\textdegree & 112 & 2.8 & 1.5 (1.2-2.0) & 1.9 & $\pm$0.44 / 1\% & 13~nm \\
\bottomrule
\end{tabular}

\par\smallskip
\parbox{\linewidth}{\footnotesize $^a$ Broad tilt distribution. $^b$ Aligning geometry ($\theta^*$ close to 180\textdegree): fast precession on a narrow cone with low phase coherence. $^c$ Phase statistics use the 12 trajectories that stayed within the grid for 1~s. Tilt and orbit use all 16 records.}
\end{table}

Movies~S1 and S2 show one Brownian trajectory each of SiO$_2$@SiC at 20~mW and SiO$_2$@Si at 200~mW, respectively. Each movie is taken from a separate short record (0.12 and 0.15~s) with its own random numbers, so the mean rates displayed in the movies, 401 and 128~Hz, differ from the ensemble means in Table~\ref{tab:bdall} within the scatter of a single record. At matched geometry and power, replacing the silica core with an air core or an $n_w$ core raises $\Pe_\varphi$ by 20-50\%, as listed in Table~\ref{tab:bdall}. Most of the fast precession of the $n_w$@Si design with $a/b=100/67$~nm comes from the $\Omega_\rho\cot\theta$ term. In the dynamics, the Si designs with tilted equilibria have a transverse orbit below 0.5~nm (at the 125\textdegree\ tilt, compared with the static $\ell=-3.7$~nm of SiO$_2$@Si for $\hat u\perp z$). At 5~mW, 4 of the 16 $n_w$@SiC trajectories leave the grid within 1~s.

For the absorbing designs at 90~mW (16-32 trajectories of 2~s each, all trapped), the measured precession agrees to within 1-5\% with $\tau_z/\gamma_r$ averaged along the trajectories. By contrast, the static rates $\Omega_z$ of Table~\ref{tab:thermal} refer to $z^*$ and uniformly distributed orientations. The eccentric Au design precesses 4.5\% slower, about 3\% of which arises from the extra translational drag of the shell-center orbit, $\gamma_t\ell^2\langle u_\perp^2\rangle$. The excess variance of the transverse position of the eccentric designs matches the orbit term $\ell^2\langle u_x^2\rangle$ to within 10\%.

\begin{figure}[!tp]
\centering
\includegraphics[width=0.92\textwidth]{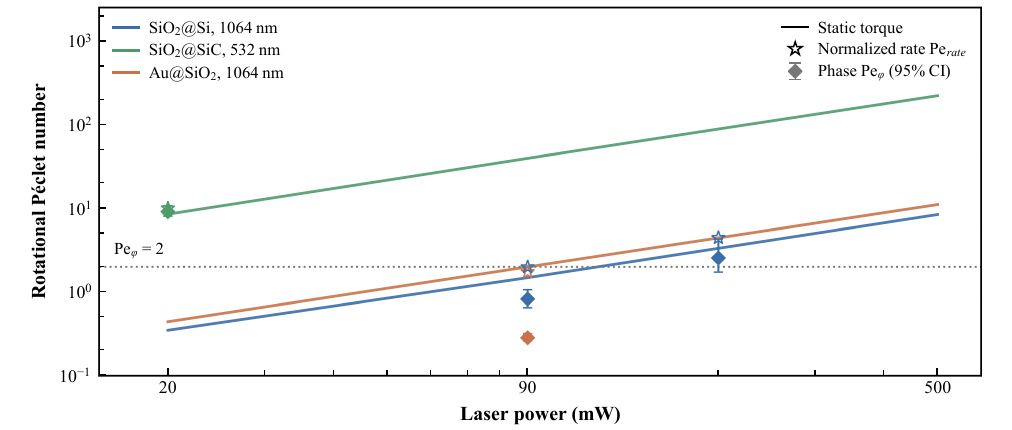}
\caption{Rotational P\'eclet numbers versus laser power. Lines show Boltzmann-weighted static axial-torque estimates. Open stars show the normalized Brownian precession rate $\Pe_\mathrm{rate}=\langle\dot\varphi\rangle/D_r$. Filled diamonds show the phase coherence $\Pe_\varphi=\langle\dot\varphi\rangle/D_\varphi$ with 95\% intervals. Brownian results are shown for SiO$_2$@Si at 1064~nm (blue, 90 and 200~mW), SiO$_2$@SiC at 532~nm (green, 20~mW) and Au@SiO$_2$ at 1064~nm (orange, 90~mW). The unlabeled major tick marks 200~mW. The dotted line marks $\Pe_\varphi=2$.}
\label{fig:power}
\end{figure}

Fig.~\ref{fig:power} shows how the static estimate, the normalized rate and the phase coherence of the silica-core designs and the absorbing reference change with power. The static lines are Boltzmann-weighted over the tilt potential and use the axial torque only.

\section{Readout channels}

\paragraph{Position channel.} The optical center is the point on the eccentric axis that lies on the beam axis at transverse force balance. Lag-antisymmetric position correlations diagnose nonconservative circulation~\cite{Pesce2009}. In our model, the shell center of an eccentric particle circles the optical center at the precession frequency, with radius $\ell$ for $\hat u\perp z$. The $x$--$y$ cross-correlation of a position signal that follows the shell center acquires a helicity-odd antisymmetric part $A(\Delta t)$. At $\Delta t = 1$~ms and 90~mW, the shell center gives $A = 41.6\pm0.6$~nm$^2$ (TiO$_2$ core) and $88.5\pm1.1$~nm$^2$ (Au core). The fluorescence centroid of a uniformly dye-doped shell gives 121.3 and 103.6~nm$^2$ for the same two cores. A coaxial 532-nm probe beam on the Au design, whose optical center lies on the far side of the plasmonic core (effective orbit $\approx -50$~nm), gives $337.8\pm3.3$~nm$^2$. The trapping-beam quadrant photodiode measures the optical force. Because the trap holds the optical center on the axis in this model, the spin signal of this detector is small ($A \approx -0.8\pm0.4$~nm$^2$). Concentric controls with similar axial-torque ratios give $|A| < 1$~nm$^2$ at this lag in each tested channel. The eccentric-particle signal reverses sign under CP helicity reversal, as expected for an achiral particle.

\paragraph{Polarization channel.} In an axially symmetric collection cone, the total scattered power is independent of the azimuth of $\hat u$. The rotation appears instead as a $2\Omega$ modulation behind a linear polarizer, as listed in Table~\ref{tab:pol}. The polarization channel uses an orientation surrogate of the scattered power collected through NA~1.2 (forward and backward) behind $x$, $y$ and $\pm45$\textdegree\ analyzers and in total intensity.

For a particle on the beam axis, the CP focus is invariant under rotations about $z$ up to a global phase. With axially symmetric collection optics, $s_1+is_2$ therefore depends on the azimuth only through $e^{2i\varphi}$, both for scattered light alone and with the transmitted beam. The transmitted beam changes the tilt-dependent amplitude and the normalization, and it preserves the azimuthal factor that carries the direction of rotation.

\begin{table}[!tp]
\centering
\caption{Polarization readout of the two silica-core designs and the absorbing references at 20~mW ($\hat u\perp z$, shell center at $z^*$, CP$+$ NA~1.2 focus, scattered light only, NA~1.2 collection, $x$ polarizer; far field projected onto the laboratory $x$ axis). The absorbing references are evaluated at 1064~nm. Collected powers are the mean powers transmitted through the single $x$ polarizer under laboratory-$x$ projection. The forward projected modulation values of the silica-core designs, 7.3\% and 4.2\%, are those listed in Table~\ref{tab:tol}; aplanatic collimation, the collection model of Table~\ref{tab:instr}, gives similar values of 7.7\% (SiO$_2$@SiC) and 4.6\% (SiO$_2$@Si).}
\label{tab:pol}
\small\setlength{\tabcolsep}{4pt}
\begin{tabular}{@{}lccc@{}}
\toprule
design & \hd{$P_\mathrm{sca}$\\(\textmu W)} & \hd{forward ($x$ pol.):\\power (\textmu W) / modulation} & \hd{backward ($x$ pol.):\\power (\textmu W) / modulation} \\
\midrule
SiO$_2$@SiC, $a/b/d=90/70/15$~nm, 532~nm & 3656 & 1033 / 7.3\% & 21 / 4.1\% \\
SiO$_2$@Si, $a/b/d=100/50/45$~nm, 1064~nm & 751 & 157 / 4.2\% & 62 / 1.7\% \\
\midrule
TiO$_{2-x}$@SiO$_2$, $\varepsilon'' = 0.02$ & 23.6 & 3.8 / 0.14\% & 3.1 / 0.04\% \\
Au@SiO$_2$, $b = 30$~nm & 12.8 & 2.0 / 0.61\% & 1.8 / 0.11\% \\
\bottomrule
\end{tabular}
\end{table}

\begin{figure}[!tp]
\centering
\includegraphics[width=\textwidth]{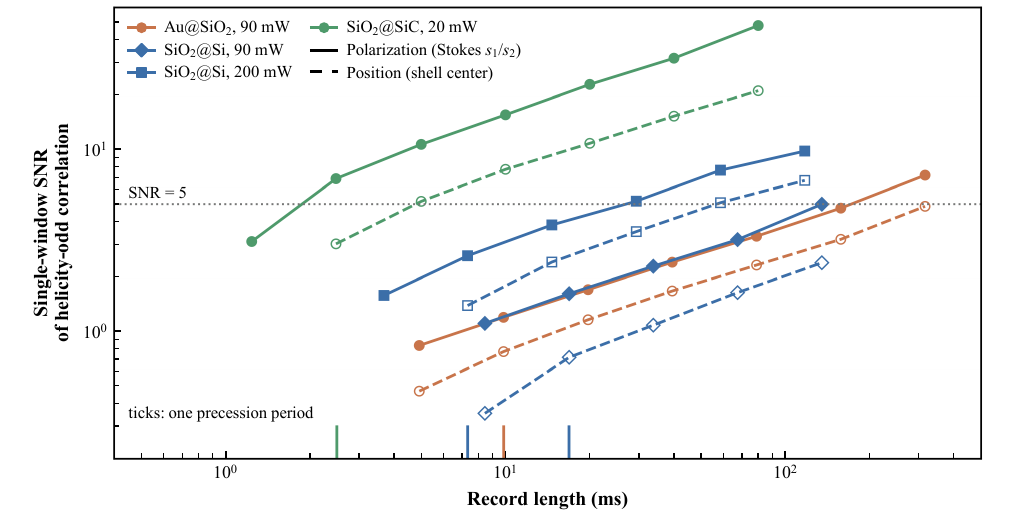}
\caption{Single-window signal-to-noise ratio (SNR) of the helicity-odd correlation versus window length in the Brownian-dynamics records. Solid lines and filled markers show the polarization channel (normalized forward Stokes signals $s_1$, $s_2$). Dashed lines and open markers show the shell-center position channel. Orange circles denote Au@SiO$_2$ at 90~mW, blue diamonds and squares denote SiO$_2$@Si at 90 and 200~mW, respectively, and green circles denote SiO$_2$@SiC at 20~mW. Colored ticks mark one precession period per design and the dotted line marks SNR~$=5$.}
\label{fig:snr}
\end{figure}

\paragraph{Record length for detection.} We evaluate detectability directly on the simulated records. We cut each trajectory into non-overlapping windows of length $T_w$, from half a mean period to 128 mean periods. For each channel we choose the lag $\Delta t_p$ that maximizes $|A|$ in the full records over lags shorter than one mean period. We then compute the lag-antisymmetric correlation $A(\Delta t_p)$ in each window after subtracting the window means. The sign fraction uses the full-record sign at the same lag as its reference. The single-window signal-to-noise ratio (SNR) is $|\langle A\rangle|/\mathrm{std}(A)$ over all windows. It is shown in Fig.~\ref{fig:snr} and grows as $T_w^{1/2}$ beyond a few periods. The record length $T_\mathrm{SNR5}$, listed in Table~\ref{tab:readout}, is interpolated where the ratio crosses 5. When $T_\mathrm{SNR5}$ exceeds the longest window length, it is extrapolated from that window with SNR~$\propto T_w^{1/2}$, and extrapolated values are marked.

\begin{table}[!tp]
\centering
\caption{Detectability from the Brownian-dynamics records (thermal and orientational noise only, scattered light for polarization). $s_1$: rms of the normalized forward Stokes signal; SNR and sign: single-window signal-to-noise ratio of the polarization correlation and fraction of windows matching the full-record correlation sign, for windows of one mean period; $T_\mathrm{SNR5}$: record length for SNR~5.}
\label{tab:readout}
\small\setlength{\tabcolsep}{4pt}
\begin{tabular}{@{}lccccccc@{}}
\toprule
design & \hd{$\lambda$ (nm),\\$P$ (mW)} & \hd{period\\(ms)} & \hd{$s_1$\\rms} & \hd{SNR,\\1 period} & \hd{sign,\\1 period} & \hd{$T_\mathrm{SNR5}$\\position} & \hd{$T_\mathrm{SNR5}$\\polarization} \\
\midrule
Au@SiO$_2$, $b = 30$ & 1064, 90 & 9.9 & 0.3\% & 1.2 & 91\% & 333~ms$^a$ & 172~ms \\
air@Si 100/50 & 1064, 90 & 12.8 & 2.3\% & 1.8 & 96\% & 437~ms$^a$ & 94~ms \\
air@Si 100/50 & 1064, 200 & 5.6 & 2.3\% & 3.0 & 99.7\% & 31~ms & 14~ms \\
SiO$_2$@Si 100/50 & 1064, 90 & 16.9 & 2.0\% & 1.6 & 95\% & 594~ms$^a$ & 135~ms$^a$ \\
SiO$_2$@Si 100/50 & 1064, 200 & 7.3 & 2.0\% & 2.6 & 99.6\% & 57~ms & 27~ms \\
$n_w$@Si 100/67 & 1064, 200 & 4.0 & 0.7\% & 1.2 & 92\% & 877~ms$^a$ & 74~ms$^a$ \\
$n_w$@SiC 90/70 & 532, 20 & 2.1 & 5.8\% & 7.6 & 100\% & 3.2~ms & 1.4~ms \\
air@SiC 90/70 & 532, 20 & 1.6 & 7.6\% & 5.1 & 100\% & 1.9~ms & 1.5~ms \\
SiO$_2$@SiC 90/70 & 532, 20 & 2.5 & 5.0\% & 6.9 & 100\% & 4.8~ms & 1.9~ms \\
$n_w$@SiC 90/70 & 532, 5 & 8.9 & 5.2\% & 2.3 & 99\% & 124~ms & 41~ms$^b$ \\
\bottomrule
\end{tabular}

\par\smallskip
\parbox{\linewidth}{\footnotesize $^a$ Beyond the longest window available in the records; extrapolated from it with SNR~$\propto T_w^{1/2}$. $^b$ For the 5-mW row, the window statistics use the 12 surviving trajectories and the rms $s_1$ uses all 16 records.}
\end{table}

\paragraph{Instrument model.} To include the optics and the detector, we propagate the transmitted beam and the scattered field to the far field and collimate them with aplanatic lenses~\cite{Novotny2012}: the condenser in the forward direction (numerical aperture NA$_c$) and the trapping objective in the backward direction (NA~1.2). A ray leaving at polar angle $\vartheta$ and azimuth $\phi$ reaches the pupil with the field $F_\vartheta\hat e_\rho+F_\phi\hat e_\phi$, and each Stokes signal is the pupil integral of the corresponding analyzer intensity. In the forward direction, the outgoing part of the focused beam, $-2\pi i\,\mathbf e(\hat r)\,e^{ik_br}/(k_br)$ with $\mathbf e$ the Richards--Wolf angular amplitude, adds to the scattered far field. The Stokes signals then contain the interference (heterodyne) term between the transmitted beam and the cross-polarized scattered light. For the empty trap, the collected light is circularly polarized ($S_1=S_2=0$, $S_3=S_0$). With a particle present, the power over both hemispheres equals the beam power minus the absorbed power to within 0.05\%. The helicity-odd signal is the $2\Omega$ line of $s_1+is_2=(S_1+iS_2)/S_0$. Table~\ref{tab:instr} lists its relative amplitude $m$ with $\hat u$ at the equilibrium tilt.

The transmitted beam dominates $S_0$, so forward heterodyne detection gives a smaller relative modulation than the scattered light alone, and the absolute $2\Omega$ signal is 1.6 (SiO$_2$@SiC) and 5 (SiO$_2$@Si) times larger. For a trapping beam with filling factor 1 and NA~1.2, the forward scattered light shares the cone of the transmitted beam, so the scattered-light values serve as a reference for the Brownian records. For the high-index designs, a condenser of NA~0.5 lowers $m$ by 12-15\%. Scalar, polarization-independent phase aberrations cancel in this ideal full-pupil collection model because the Stokes signals are local products of the two field components. Polarization-dependent aberrations and finite detector acceptance call for instrument-specific modeling. Axial displacements of $\pm20$~nm change the forward signal by $\pm8\%$ (SiC) and $\pm4\%$ (Si), with phase shifts below 0.003~rad.

A balanced two-arm polarimeter with quantum efficiency $\eta_\mathrm{d}=0.8$ adds white shot noise to $s_1$ and $s_2$ with a one-sided spectral density $S_\mathrm{shot}=4\hbar\omega/(\eta_\mathrm{d}S_0)$. The formal amplitude-estimation time $25S_\mathrm{shot}/m^2$, of order $10^{-11}$-$10^{-10}$~s for the high-index designs, indicates a small photon-noise contribution on the millisecond windows used here. The time needed to infer the rotation direction is set by the temporal evolution of the signal and the detector bandwidth. The last column of Table~\ref{tab:instr} gives a heuristic technical-noise budget, obtained by setting the ideal amplitude-estimation time $25S_\mathrm{tech}/m^2$ to 10\% of the Brownian $T_\mathrm{SNR5}$. This budget is about $3$-$4\times10^{-5}$~Hz$^{-1/2}$ in forward heterodyne detection and $1.1$-$1.5\times10^{-4}$~Hz$^{-1/2}$ in backward detection. For the weakly anisotropic absorbing reference, the forward limit falls to $2.5\times10^{-6}$~Hz$^{-1/2}$, so this design tolerates about an order of magnitude less technical noise. Laser intensity noise cancels in the normalized signals of a balanced detector, and the detection bandwidth needed ($2\Omega/2\pi\lesssim1.3$~kHz) is modest.

\begin{table}[!tp]
\centering
\caption{Polarization readout through realistic collection optics at the working powers, $\hat u$ at the equilibrium tilt (Au@SiO$_2$: $\hat u\perp z$). $S_0$: collected power; $m$: relative amplitude of the helicity-odd $2\Omega$ line of $s_1+is_2$; shot noise: amplitude density on $s_1$, $s_2$ for $\eta_\mathrm{d}=0.8$; noise budget: heuristic technical-noise amplitude density obtained from $25S_\mathrm{tech}/m^2=0.1T_\mathrm{SNR5}$ with $T_\mathrm{SNR5}$ from Table~\ref{tab:readout}; this budget serves as a design target for the detector.}
\label{tab:instr}
\footnotesize\setlength{\tabcolsep}{4pt}
\begin{tabular}{@{}llcccc@{}}
\toprule
design & configuration & $S_0$ & $m$ & \hd{shot noise\\(Hz$^{-1/2}$)} & \hd{noise budget\\(Hz$^{-1/2}$)} \\
\midrule
SiO$_2$@SiC, 20~mW & forward, NA$_c$ 1.2, with beam & 18.9~mW & 1.61\% & $9.9\times10^{-9}$ & $4.4\times10^{-5}$ \\
 & forward, NA$_c$ 0.5, with beam & 8.63~mW & 1.41\% & $1.5\times10^{-8}$ & $3.8\times10^{-5}$ \\
 & backward, NA 1.2 & 66.5~\textmu W & 4.14\% & $1.7\times10^{-7}$ & $1.1\times10^{-4}$ \\
SiO$_2$@Si, 200~mW & forward, NA$_c$ 1.2, with beam & 196~mW & 0.31\% & $2.2\times10^{-9}$ & $3.2\times10^{-5}$ \\
 & forward, NA$_c$ 0.5, with beam & 75.2~mW & 0.26\% & $3.5\times10^{-9}$ & $2.7\times10^{-5}$ \\
 & backward, NA 1.2 & 1.4~mW & 1.46\% & $2.6\times10^{-8}$ & $1.5\times10^{-4}$ \\
Au@SiO$_2$, 90~mW & forward, NA$_c$ 1.2, with beam & 89.9~mW & 0.010\% & $3.2\times10^{-9}$ & $2.5\times10^{-6}$ \\
 & forward, NA$_c$ 0.5, with beam & 30.6~mW & 0.002\% & $5.5\times10^{-9}$ & $4.9\times10^{-7}$ \\
 & backward, NA 1.2 & 18.1~\textmu W & 0.12\% & $2.3\times10^{-7}$ & $3.0\times10^{-5}$ \\
\bottomrule
\end{tabular}
\end{table}

\section{Birefringence of 4H-SiC and crystal-axis dynamics}
\label{sec:biref}

We use 4H-SiC as a quantitative test case for the birefringence of practical shells. Evaluating the Sellmeier fits for positive-uniaxial 4H-SiC in Eqs.~(3) and (4) of Wang et~al.~\cite{Wang2013} at 532~nm gives $n_o\approx2.66764$ and $n_e\approx2.72333$. The calculations use $n_o = 2.6677$ and $n_e = 2.7233$, each within $7\times10^{-5}$ of the fitted value. These indices are quoted as 2.668 and 2.723 below. For comparison, Singh et~al.\ measured $n_o=2.6689$ and $n_e=2.7167$ at 532.1~nm in hexagonal SiC of undetermined polytype~\cite{Singh1971}. The sensitivity of the 4H-SiC model to the refractive indices is quantified below and in Section~\ref{sec:tol}. The isotropic design index 2.69 is close to the orientation-averaged index $[(2\varepsilon_o+\varepsilon_e)/3]^{1/2} = 2.686$. At the fixed position $z = 0.3252$~\textmu m, for isotropic shells and $\hat u = +\hat x$, the T-matrix gives $\tau_z = 3.420$, 3.707 and $4.175\times10^{-20}$~N\,m for $n = n_o$, 2.69 and $n_e$ ($-8\%$ and $+13\%$ relative to the design value). At the axial-force zero of each index, which moves downstream as the index grows, $\Pe_{0,20}$ changes by only $-4\%$ to $+5\%$, as reported in Section~\ref{sec:tol}.

We model uniaxial shells with discrete-dipole calculations~\cite{Draine1994} and take differences from an isotropic $n_o$ shell on the same lattice. The calculations use lattice-dispersion-relation polarizabilities~\cite{Draine1993} and quadratic extrapolation in the lattice spacing~\cite{Yurkin2006}, with spacings down to 1.8~nm. This subtraction cancels most of the lattice error before extrapolation. Boundary cells carry volume-weighted Lorentz--Lorenz factors computed from $6^3$ sub-points, so the 5-nm wall enters through volume fractions, and the polarizabilities are evaluated with $S = 0$. For a homogeneous SiC sphere ($a = 90$~nm, 532~nm), the extrapolated $F_z$ differs from Mie theory by 0.25\%. As controls, the isotropic $n_o$ and $n_e$ shells reproduce the T-matrix results to within 1.5\% (3\% for $F_z$; 0.1\% for $\tau_z$), and a null test on the same lattice gives $|\tau_z| < 3\times10^{-24}$~N\,m.

\begin{table}[!tp]
\centering
\caption{Effect of a uniaxial 4H-SiC shell (SiO$_2$@SiC, $\hat u = +\hat x$, $z=0.3252$~\textmu m, 20~mW; differences from the isotropic $n_o$ shell). DDA: discrete-dipole approximation, extrapolated; field: Maxwell stress of the first-order corrected field about the orientation-averaged permittivity $(2\varepsilon_o+\varepsilon_e)/3$, including its quadratic stress term. Torques in $10^{-21}$~N\,m, forces in fN.}
\label{tab:biref}
\footnotesize\setlength{\tabcolsep}{4pt}
\begin{tabular}{@{}lcccccc@{}}
\toprule
 & \multicolumn{2}{c}{$\Delta \tau_z$} & \multicolumn{2}{c}{torque about $\hat u$, $\tau_x$} & \multicolumn{2}{c}{$\Delta F_z$} \\
crystal axis & DDA & field & DDA & field & DDA & field \\
\midrule
$\hat c\parallel\hat u$ & $+0.32$ ($+0.9\%$) & $-0.24$ & 0 & 0 & $+71$ & $+64$ \\
$\hat c\perp\hat u$, transverse ($\hat y$) & $+7.5$ ($+22\%$) & $+7.0$ & $+9.9$ & $+10.0$ & $+110$ & $+102$ \\
$\hat c\perp\hat u$, axial ($\hat z$) & $+1.46$ ($+4\%$) & $+1.31$ & $-9.9$ & $-10.1$ & $+138$ & $+136$ \\
$\hat c\perp\hat u$, 45\textdegree\ between & $+7.7$ & $+7.4$ & $-19.4$ & $-19.2$ & $+185$ & $+183$ \\
\bottomrule
\end{tabular}
\end{table}

With $\hat u$ along the beam axis and $\hat c\perp z$, where the eccentric shape produces zero spin torque by symmetry, birefringence alone gives $\tau_z \approx 0.97\times10^{-21}$~N\,m, about 3\% of the geometric torque with $\hat u\perp z$. For $\hat c\perp\hat u$, the torque about $\hat u$ favors a particular rotation angle of the particle about its eccentric axis. With $\psi$ the angle of $\hat c$ from the transverse direction toward the beam axis, first-order interpolation gives $\tau_x(\psi) \approx 9.9\times10^{-21}\cos2\psi - 1.94\times10^{-20}\sin2\psi$~N\,m. This torque predicts a stable angle $\psi^* \approx 13$\textdegree\ and a potential-well depth of about 5\,$k_BT$ at 20~mW (proportional to power). At $\psi^*$, $\tau_z \approx 4.29\times10^{-20}$~N\,m (16\% above the design value), $\tau_y \approx -1.87\times10^{-20}$~N\,m and $F_z \approx -436$~fN (design $-450$~fN). At this tested position and orientation, the estimated single-crystal 4H-SiC $\tau_z$ keeps the sign of the isotropic design and ranges from $-7\%$ ($\hat c\parallel\hat u$) to $+16\%$ ($\hat c\perp\hat u$, at $\psi^*$) relative to the isotropic design value. These static discrete-dipole results refer to one position and one orientation of $\hat u$. The first-order model below extends the analysis to the sampled positions and orientations.

\paragraph{First-order T-matrix of a birefringent shell.} The birefringence is small ($\varepsilon_e-\varepsilon_o=0.30$, 4\% of $\varepsilon$), so we treat it as a uniform perturbation of the shell permittivity about the orientation-averaged value, $\delta\varepsilon=(\varepsilon_e-\varepsilon_o)(\hat c\hat c^{\mathsf T}-\mathsf I/3)$, and correct the T-matrix to first order (distorted-wave Born approximation). Here $\varepsilon_o$ and $\varepsilon_e$ are the ordinary and extraordinary relative permittivities, $\hat c$ is the crystal axis and $\mathsf I$ is the identity tensor. The change in the element that couples the incident wave $\mu$ to the scattered wave $\nu$ is
\begin{equation}
\delta T_{\nu\mu}=i k_b k_0^2\,(-1)^{m_\nu}\int_\mathrm{shell}\mathbf E_{\bar\nu}\cdot\delta\varepsilon\,\mathbf E_\mu\,\mathrm dV ,
\end{equation}
where $k_0=2\pi/\lambda$, $k_b=n_wk_0$, $\mathbf E_\mu$ is the field in the shell of the isotropic particle excited by the regular wave $\mu$ (regular waves about the shell center plus outgoing waves about the core center, taken from the T-matrix solution) and $\bar\nu=(n,-m)$ is the reciprocal partner of the outgoing wave $\nu=(n,m)$ of the same type. The integral runs, along each ray from the shell center, from the core surface to the outer surface (Gauss quadrature, $16\times48\times32$ points). For an isotropic $\delta\varepsilon$, the formula reproduces the numerical derivative of the full T-matrix with respect to the shell permittivity to $5\times10^{-8}$. For the birefringent shell, the Maxwell stress of the corrected field reproduces the discrete-dipole torque about $\hat u$ to 2\%, the change of $\tau_z$ to $0.6\times10^{-21}$~N\,m (1.5\% of $\tau_z$) and the change of $F_z$ to 8~fN, as listed in Table~\ref{tab:biref}. This static comparison includes the quadratic stress term of the first-order field, whereas the dynamical surrogate below retains only the linear force and torque response. Evaluated about the same orientation-averaged permittivity for the configurations listed in Table~\ref{tab:biref}, this linear part reproduces the discrete-dipole torque about $\hat u$ to 2.2\%, the change of $\tau_z$ to $1.1\times10^{-21}$~N\,m (3\% of $\tau_z$) and the change of $F_z$ to 3.4~fN. The surrogate differs from this check only in its reference index (2.690 instead of 2.686).

\begin{figure}[!tp]
\centering
\includegraphics[width=\textwidth]{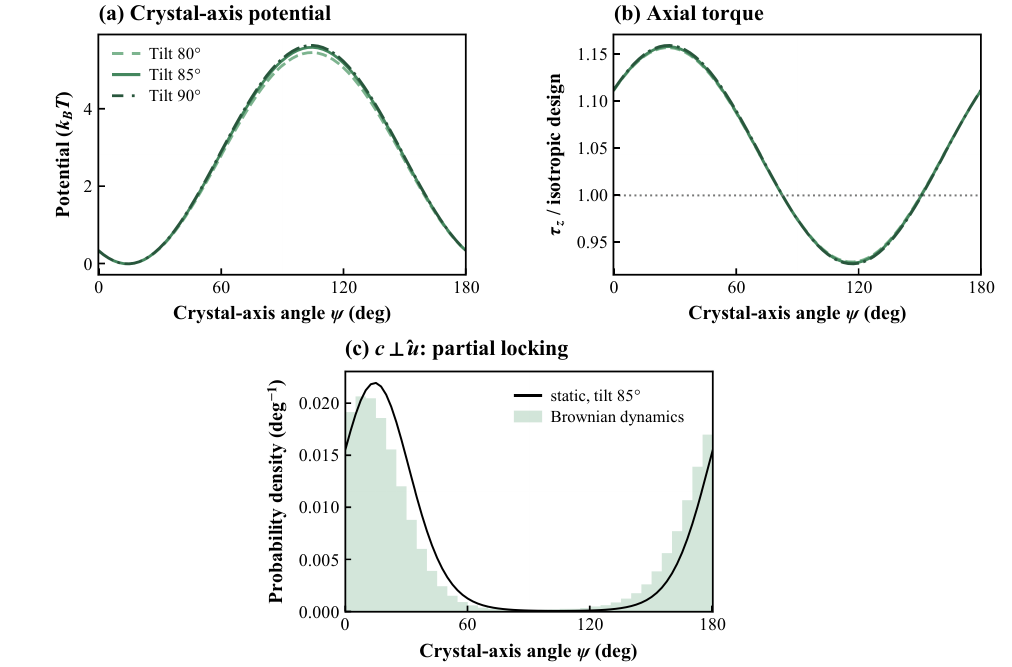}
\caption{Crystal-axis dynamics of a single-crystal 4H-SiC shell (SiO$_2$@SiC, 20~mW, $\hat c\perp\hat u$). (a) Potential for rotation about $\hat u$ at the trap center, with $\psi$ measured from the transverse direction toward the projected beam axis. Dashed, solid and dash-dotted lines denote tilts of 80\textdegree, 85\textdegree\ and 90\textdegree, respectively. (b) Axial torque $\tau_z$ versus $\psi$ for the same tilts, relative to the isotropic design (dotted line). (c) Distribution of $\psi$ in the Brownian dynamics (shaded histogram) and Boltzmann weight of the static potential at 85\textdegree\ tilt (black line). Precession-induced drag shifts and broadens the distribution.}
\label{fig:cax}
\end{figure}

\paragraph{Crystal-axis dynamics.} The surrogate retains the nominal isotropic design index $n_s=2.69$ and adds the traceless perturbation with $\varepsilon_e-\varepsilon_o$ from 4H-SiC. Its orientation-averaged permittivity is therefore the design value, slightly above that of 4H-SiC ($n=2.686$). This offset shifts both principal indices up by 0.004. The force and torque correction is extracted as $[X(T_\mathrm{iso}+\delta T)-X(T_\mathrm{iso}-\delta T)]/2$, keeping only terms linear in $\delta\varepsilon$. Here $T_\mathrm{iso}$ is the T-matrix of the isotropic particle and $\delta T$ is its first-order correction. Because $\delta\varepsilon$ is linear in $\hat c\hat c^{\mathsf T}$, the birefringent correction to the force and torque is a sum of five responses to the traceless basis tensors, each tabulated in the same way as the isotropic surrogate (positions within 0.1~\textmu m of the axis and 0.1~\textmu m of $z=0.30$~\textmu m, harmonics of degree $\le6$ in $\hat u$; error below 1\% against direct evaluation). The Brownian dynamics then follow the full rigid-body orientation: $\hat u$ and $\hat c$ are rotated together by $\boldsymbol\phi=\boldsymbol\tau\,\mathrm dt/\gamma_r+\sqrt{2k_BT_r/\gamma_r}\,\mathrm d\mathbf W$. The random numbers match those of the isotropic run, which is repeated with the same integrator as a control (400.5~Hz, $\Pe_\varphi=9.1$). Table~\ref{tab:cax} and Fig.~\ref{fig:cax} summarize the results for three fixed orientations of the crystal axis in the particle.

\begin{table}[!tp]
\centering
\caption{Brownian dynamics of SiO$_2$@SiC with a single-crystal 4H-SiC shell at 20~mW (16 trajectories of 0.6~s each, with the same random numbers in all runs). The isotropic control is a separate run, so its 95\% interval differs slightly from that in Table~\ref{tab:bdall}. $\langle \tau_z\rangle$: mean axial torque relative to the isotropic control; crystal axis: circular order parameter of $\psi$ (1 = fixed; $|\langle e^{2i\psi}\rangle|$ for $\hat c\perp\hat u$, whose equivalent wells are half a turn apart, and $|\langle e^{i\psi}\rangle|$ for $\hat c$ at 45\textdegree), rms deviation from its mean and completed half-turn slips per second.}
\label{tab:cax}
\footnotesize\setlength{\tabcolsep}{4pt}
\begin{tabular}{@{}lcccccc@{}}
\toprule
crystal axis in the particle & $f$ (Hz) & $\Pe_\mathrm{rate}$ & $\Pe_\varphi$ (95\%) & tilt & $\langle \tau_z\rangle$ & crystal axis \\
\midrule
isotropic shell (control) & 400 & 10.0 & 9.1 (7.9-11.0) & 85\textdegree$\,\pm\,$11\textdegree & -- & -- \\
$\hat c\parallel\hat u$ & 363 & 9.1 & 8.3 (7.1-10.1) & 89\textdegree$\,\pm\,$9\textdegree & $-8\%$ & -- \\
$\hat c$ at 45\textdegree\ to $\hat u$ & 400 & 9.9 & 9.3 (8.0-10.6) & 87\textdegree$\,\pm\,$10\textdegree & $+1\%$ & 0.81, 42\textdegree \\
$\hat c\perp\hat u$ & 442 & 11.0 & 10.1 (8.7-11.6) & 85\textdegree$\,\pm\,$11\textdegree & $+11\%$ & 0.76, 22\textdegree; 12 slips/s \\
\bottomrule
\end{tabular}
\end{table}

With $\hat c\perp\hat u$, the torque about $\hat u$ favors $\psi^*\approx13$-15\textdegree\ in a well of 5.2-5.6\,$k_BT$ at 20~mW for tilts of 75-90\textdegree, and at that angle $\tau_z$ is 15\% above the isotropic value, as shown in Fig.~\ref{fig:cax}a,b. In the dynamics, the crystal axis remains near this angle (circular order parameter 0.76, rms deviation 22\textdegree), but it slips between neighboring wells, which are half a turn apart. Counting a slip only when the axis reaches the inner $\pm30$-60\textdegree\ of the next well gives 12 completed slips per second, about one every 37 precession periods, independent of the sampling interval (10-200~\textmu s) and of this threshold. A plain count of well-boundary crossings also includes immediate recrossings and depends on the sampling interval (75, 37 and 20 per second at 10, 40 and 200~\textmu s). The slips occur predominantly in one direction (net 10.2 per second) because precession at tilt $\theta$ turns the local frame about $\hat u$ at $\langle\dot\varphi\cos\theta\rangle=229$~rad\,s$^{-1}$, whereas the birefringent torque turns the crystal about $\hat u$ at only $\langle \tau_u\rangle/\gamma_r=201$~rad\,s$^{-1}$. The axis therefore lags behind the frame, and this deficit alone predicts 8.8 slips per second. Averaged over these motions, $\tau_z$ is 11\% above the isotropic value. With $\hat c\parallel\hat u$, the particle stays axially symmetric and $\tau_z$ is 8\% lower. With the crystal axis at 45\textdegree\ to $\hat u$, the restoring torque is weaker: the axis wanders (order parameter 0.81, rms deviation 42\textdegree), and $\tau_z$ averages within 1\% of the isotropic value. Table~\ref{tab:cax} lists the resulting precession frequencies and phase coherence, which Fig.~7d of the main text plots. A polycrystalline shell would call for an effective-index model.

\section{Tolerance of the silica-core designs}
\label{sec:tol}
\begin{table}[!tp]
\centering
\caption{Tolerance of the silica-core designs (static, 20~mW). Nominal designs: SiO$_2$@Si with $a/b/d=100/50/45$~nm ($n_s=3.56+10^{-4}i$, 1064~nm) and SiO$_2$@SiC with $a/b/d=90/70/15$~nm ($n_s=2.69$, 532~nm), both with a 5-nm minimum wall. $\Pe_{0,20}$: orientation average / $\hat u\perp z$; $\theta^*$: equilibrium tilt; tilt range: depth of the tilt potential; modulation: forward $2\Omega$ polarization modulation of the scattered light for $\hat u\perp z$, with the far-field projection of Table~\ref{tab:pol}; aplanatic collection, as in Table~\ref{tab:instr}, gives 4.6\% and 7.7\% for the two nominal designs.}
\label{tab:tol}
\footnotesize\setlength{\tabcolsep}{3.5pt}
\begin{tabular}{@{}lcccccccc@{}}
\toprule
parameter & value & \hd{$z^*$\\(\textmu m)} & \hd{barrier\\($k_BT$)} & $\Pe_{0,20}$ & \hd{$\Delta T_0$\\(K)} & $\theta^*$ & \hd{tilt range\\($k_BT$)} & \hd{modu-\\lation} \\
\midrule
\multicolumn{9}{@{}l}{\emph{SiO$_2$@Si, 1064~nm}} \\
outer radius $a$ (nm) & 95 & 0.532 & 56 & 0.25 / 0.36 & 0.21 & 135\textdegree & 5.8 & 3.7\% \\
 & 97.5 & 0.567 & 51 & 0.30 / 0.43 & 0.22 & 130\textdegree & 6.6 & 4.0\% \\
 & 100 & 0.601 & 46 & 0.35 / 0.51 & 0.24 & 125\textdegree & 7.5 & 4.2\% \\
 & 102.5 & 0.635 & 41 & 0.42 / 0.61 & 0.25 & 125\textdegree & 8.4 & 4.5\% \\
 & 105 & 0.668 & 35 & 0.50 / 0.73 & 0.27 & 120\textdegree & 9.4 & 4.8\% \\
core radius $b$ (nm) & 45 & 0.618 & 43 & 0.25 / 0.36 & 0.24 & 120\textdegree & 6.4 & 3.7\% \\
 & 47.5 & 0.610 & 44 & 0.30 / 0.44 & 0.24 & 125\textdegree & 6.9 & 4.0\% \\
 & 52.5 & 0.591 & 48 & 0.41 / 0.60 & 0.24 & 130\textdegree & 7.9 & 4.5\% \\
 & 55 & 0.580 & 51 & 0.46 / 0.68 & 0.23 & 135\textdegree & 8.3 & 4.6\% \\
minimum wall (nm) & 2.5 & 0.607 & 45 & 0.38 / 0.56 & 0.23 & 125\textdegree & 7.6 & 4.7\% \\
 & 7.5 & 0.595 & 48 & 0.32 / 0.47 & 0.24 & 130\textdegree & 7.3 & 3.8\% \\
 & 10 & 0.590 & 49 & 0.30 / 0.43 & 0.24 & 135\textdegree & 7.1 & 3.4\% \\
 & 15 & 0.580 & 52 & 0.24 / 0.35 & 0.25 & 145\textdegree & 6.6 & 2.7\% \\
shell index $n_s$ & 3.5 & 0.599 & 45 & 0.31 / 0.46 & 0.23 & 130\textdegree & 6.9 & 4.0\% \\
 & 3.53 & 0.600 & 46 & 0.33 / 0.49 & 0.23 & 130\textdegree & 7.2 & 4.1\% \\
 & 3.59 & 0.601 & 46 & 0.37 / 0.55 & 0.24 & 125\textdegree & 7.8 & 4.4\% \\
 & 3.62 & 0.601 & 47 & 0.40 / 0.58 & 0.24 & 125\textdegree & 8.1 & 4.5\% \\
shell extinction $k$ & $10^{-3}$ & 0.603 & 46 & 0.57 / 0.74 & 2.36 & 125\textdegree & 7.4 & 4.2\% \\
 & $5\times10^{-3}$ & 0.611 & 43 & 1.52 / 1.70 & 11.59 & 125\textdegree & 7.3 & 4.2\% \\
\midrule
\multicolumn{9}{@{}l}{\emph{SiO$_2$@SiC, 532~nm}} \\
outer radius $a$ (nm) & 85 & 0.228 & 87 & 2.52 / 3.78 & 0.00 & 110\textdegree & 9.5 & 4.1\% \\
 & 87.5 & 0.268 & 69 & 4.24 / 6.35 & 0.00 & 95\textdegree & 9.9 & 5.6\% \\
 & 90 & 0.325 & 37 & 6.03 / 9.01 & 0.00 & 80\textdegree & 17.9 & 7.3\% \\
 & 92.5 & 0.431 & 3 & 6.08 / 9.03 & 0.00 & 70\textdegree & 25.2 & 9.0\% \\
 & 95 & \multicolumn{7}{c}{axial-force zero lost} \\
core radius $b$ (nm) & 65 & 0.470 & 0.1 & 5.15 / 7.63 & 0.00 & 75\textdegree & 19.9 & 9.5\% \\
 & 67.5 & 0.381 & 14 & 6.41 / 9.54 & 0.00 & 75\textdegree & 21.9 & 8.5\% \\
 & 72.5 & 0.277 & 65 & 4.95 / 7.40 & 0.00 & 85\textdegree & 12.3 & 5.9\% \\
 & 75 & 0.233 & 93 & 3.54 / 5.30 & 0.00 & 95\textdegree & 7.7 & 4.5\% \\
minimum wall (nm) & 2.5 & 0.351 & 25 & 7.31 / 10.90 & 0.00 & 80\textdegree & 23.1 & 9.6\% \\
 & 7.5 & 0.303 & 51 & 4.58 / 6.85 & 0.00 & 80\textdegree & 12.8 & 5.2\% \\
 & 10 & 0.286 & 63 & 3.14 / 4.70 & 0.00 & 85\textdegree & 8.3 & 3.4\% \\
shell index $n_s$ & 2.64 & 0.304 & 49 & 5.45 / 8.13 & 0.00 & 85\textdegree & 14.7 & 6.7\% \\
 & 2.668 & 0.316 & 42 & 5.78 / 8.62 & 0.00 & 80\textdegree & 16.5 & 7.0\% \\
 & 2.723 & 0.343 & 29 & 6.33 / 9.45 & 0.00 & 75\textdegree & 20.1 & 7.7\% \\
 & 2.74 & 0.352 & 25 & 6.47 / 9.65 & 0.00 & 75\textdegree & 21.2 & 7.9\% \\
shell extinction $k$ & $10^{-4}$ & 0.325 & 37 & 6.10 / 9.07 & 1.63 & 80\textdegree & 17.9 & 7.3\% \\
 & $10^{-3}$ & 0.328 & 36 & 6.70 / 9.65 & 16.12 & 80\textdegree & 17.7 & 7.3\% \\
\bottomrule
\end{tabular}
\end{table}

Table~\ref{tab:tol} varies one parameter at a time about each silica-core design, using the static screen of Section~\ref{sec:materials} (NA~1.2, fill~1, CP+, 20~mW, orientation averages for each particle at its own axial-force zero $z^*$). The outer radius and the core radius are changed at a fixed 5-nm minimum wall (the core displacement adjusts accordingly). The wall is changed at fixed radii. Fig.~7a-c of the main text plots the outer-radius and shell-extinction subsets of these data.

The SiO$_2$@Si design is robust to these variations. For the sampled radius perturbations of $\pm5$~nm and minimum walls of 2.5-10~nm, the particle retains an axial trap with barriers of 35-56\,$k_BT$, the equilibrium remains tilted (120-135\textdegree), and $\Pe_{0,20}$ stays between 0.25 and 0.50 (design 0.35). Shell indices of 3.50-3.62 give 0.31-0.40. Weak absorption has little effect until the shell loss far exceeds the adopted crystalline-Si value ($k=10^{-4}$). The losses $k=10^{-3}$ and $5\times10^{-3}$ in Table~\ref{tab:tol} are assumed levels that bracket the material quality needed for the predicted advantage, and the corresponding torque per kelvin is given in the main text.

The SiO$_2$@SiC design tolerates changes toward less high-index material. Near its resonance, the shell scatters strongly, and more high-index material pushes the particle downstream. Thus $b=67.5$~nm lowers the barrier to 14\,$k_BT$, and $b=65$~nm leaves a negligible 0.1\,$k_BT$ barrier. Less high-index material, or a less eccentric core, deepens the trap at somewhat lower torque ($b=72.5$~nm: 65\,$k_BT$, $\Pe_{0,20}=4.9$; a 7.5-nm wall: 51\,$k_BT$, 4.6), so a target with slightly less high-index material than the nominal design is the safer choice. The index range spanning the ordinary and extraordinary indices of 4H-SiC changes $\Pe_{0,20}$ by only $-4\%$ to $+5\%$. Low absorption is important: at $k=10^{-3}$ the P\'eclet number per kelvin is still nine times that of the absorption channel at 532~nm, and $k=10^{-2}$ would give about 150~K, as found for the variant with an $n_w$ core. A transparent, high-quality 4H- or 6H-SiC shell is therefore preferable, whereas the band gap of 3C-SiC, about 2.36~eV, lies too close to the 532-nm photon energy (2.33~eV). Earlier sweeps of the air-core and $n_w$-core variants show the same trends.

\clearpage
\section*{Acknowledgments}
This work was supported by the National Natural Science Foundation of China (62405253), the National Funding Program for Postdoctoral Researchers (GZC20231397), the China Postdoctoral Science Foundation (2023M742914), and the China Postdoctoral Fellowship Program (YJC20250151).

\bibliographystyle{unsrtnat}
\bibliography{refs}